\documentclass{article}
\usepackage[margin=1in]{geometry}

\usepackage{bbding}
\usepackage[nointegrals]{wasysym}
\usepackage[utf8]{inputenc}
\usepackage{xspace}
\usepackage{mathtools}
\usepackage{url}
\usepackage{subcaption}
\usepackage{tikz}
\usetikzlibrary{arrows, fit, positioning}
\usetikzlibrary{backgrounds,automata,calc}
\usetikzlibrary{decorations.pathreplacing}
\usepackage{csquotes}
\usepackage{amsmath,amsfonts,amsthm}
\usepackage{amssymb}
\usepackage{bm,bbm}
\usepackage{enumerate}
\usepackage{paralist}
\usepackage[shortlabels]{enumitem}
\usepackage{appendix}
\usepackage{natbib}
\usepackage[pagebackref,hidelinks]{hyperref}
\usepackage[capitalize]{cleveref}
\renewcommand*{\backref}[1]{}
\renewcommand*{\backrefalt}[4]{%
    \ifcase #1
        Not cited.%
    \or
        Cited on page~#2.%
    \else
        Cited on pages~#2.%
    \fi
}

\usepackage{thmtools}
\usepackage{mathtools}
\usepackage{changepage}
\usepackage{commath}

\usepackage{algorithm}
\usepackage{algpseudocode}

\usepackage{charter}

\usepackage{mathtools}

\setlist{topsep=0.5ex,itemsep=0.1ex}

\newtheorem{theorem}{Theorem}
\newtheorem{lemma}[theorem]{Lemma}

\newtheorem*{theorem*}{Theorem}

\theoremstyle{definition}

\newtheorem{definition}[theorem]{Definition}

\usepackage{xcolor}
\title{\bfseries Equitable Partitions under Combinatorial Constraints} 

\author{Siddharth Barman\thanks{Indian Institute of Science. {\tt barman@iisc.ac.in}}}

\date{}
\begin{document}
\maketitle

\tableofcontents

\thispagestyle{empty}
\newpage
\setcounter{page}{1}

\begin{abstract}
We study the problem of partitioning a discrete ground set $E$ of $m$ elements into $n$ equal-sized subsets $E_1,\ldots,E_n$ that (i) satisfy a given combinatorial constraint (e.g., high matroid rank or knapsack feasibility) and (ii) are approximately equitable, i.e., have nearly equal values under a given set function $f$. We establish the existence of such partitions into size-$m/n$ subsets under several well-studied combinatorial constraints. Notably, our approximate equitability guarantees hold for Lipschitz set functions $f$ that need not be additive, nonnegative, or even monotone.

To this end, we develop a broadly applicable sufficient condition for obtaining approximate equitability under combinatorial constraints. As an intermediate step, which is of interest in its own right, we address the problem of partially dividing $E$ into $n$ equal-sized, pairwise disjoint subsets $A_1,\ldots,A_n$ that (i) satisfy the given combinatorial constraint, (ii) are approximately equitable, and (iii) together contain almost all the elements of $E$. Specifically, for a size parameter $s$ slightly smaller than $m/n$, we consider the family $\mathcal F_s$ of all size-$s$ subsets of $E$ that satisfy the given combinatorial constraint. We show that, if $\mathcal F_s$ is sufficiently large, then there exist $n$ pairwise disjoint subsets $A_1, \ldots,A_n \in \mathcal F_s$ that are approximately equitable with respect to any given $\lambda$-Lipschitz set function $f$. In particular, the function values of the subsets are within a multiplicative factor of $(1+\eta)$ and an additive term of $\lambda$ of one another. 

Building on this result, we obtain novel equitability guarantees under several well-studied combinatorial constraints, including those arising from cardinality, matroid rank, independence in graphs, fair clustering, and knapsack feasibility. Specifically, under appropriate parameter regimes, we show that the pairwise disjoint subsets $A_1, \ldots, A_n$ can be extended to a complete partition $E_1,\ldots,E_n$ of $E$ while preserving the given combinatorial constraint and increasing the additive term in the equitability guarantee to a polylogarithmic multiple of $\lambda$. For instance, we show that, for any $n$-block matroid of rank $r$, the ground set $E$ can be equi-partitioned into approximately equitable subsets $E_1,\ldots,E_n$, each of rank at least $r/2$. Furthermore, for graphs whose maximum degree is appropriately small relative to $n$, we show that the vertex set can be partitioned into $n$ subsets that are approximately equitable and nearly independent. 

Our approach connects approximate equitability to the chromatic numbers of Kneser hypergraphs. A key technical contribution of this work is a lower bound on the chromatic number of Kneser hypergraphs induced by large set families. Building on the classical Alon--Frankl--Lov\'asz theorem, we obtain a bound that retains a linear dependence on the deficit $t=m/n-s$. Notably, our bound holds for all large set families, without any additional structural assumptions.
\end{abstract}

\section{Introduction}
A recurring research theme across multiple areas of mathematics and computer science---including combinatorics (e.g., discrepancy theory), fair division, clustering, experimental design (covariate balancing), and statistics (balanced sampling)---is to understand when a discrete ground set $E$ can be partitioned into subsets $E_1,\ldots,E_n$ that are approximately equitable and also satisfy given combinatorial constraints. For instance, results on matroid equitability establish that if the ground set $E$ of a matroid can be partitioned into bases, then it also admits a partition into bases $E_1,\ldots,E_n$ that have nearly equal values under any given additive function; see~\cite{BercziLiuReisTarnawski2026,AkramiLiuRajVegh2026} and references therein. Similarly, in fair clustering, one seeks to partition a dataset $E$ into clusters $E_1,\ldots,E_n$ that satisfy representation constraints while achieving guarantees with respect to a (nonlinear) clustering objective; see, e.g.,~\cite{ChierichettiEtAl2017,BeraEtAl2019}.

This work develops a broadly applicable sufficient condition for achieving approximate equitability under combinatorial constraints. We apply this condition to establish the existence of approximately equitable partitions under several well-studied constraints, including those arising from matroid rank, independence in graphs, knapsack feasibility, and fair clustering. Notably, our equitability guarantees hold for Lipschitz set functions $f:2^E\to\mathbb R$ that need not be additive, nonnegative, or even monotone.

Specifically, given a ground set $E$ of $m$ elements and an integer $n\geq2$,\footnote{Throughout the paper, we assume that $n$ divides $m$. Accordingly, an \emph{equi-partition} of $E$ into $n$ parts $E_1,\ldots,E_n$ is one in which each part $E_i$ has cardinality $m/n$. This divisibility assumption is made solely for notational convenience. When $n\nmid m$, our guarantees extend to partitions in which each part has cardinality either $\lfloor m/n\rfloor$ or $\lceil m/n\rceil$.} we establish that, for a broad range of combinatorial constraints, $E$ can be partitioned into $n$ equal-sized (or nearly equal-sized) subsets $E_1,\ldots,E_n$ that (i) satisfy the given constraint and (ii) are approximately equitable.  In particular, for any given $\lambda$-Lipschitz set function $f$ and any approximation parameter $\eta \in (0,1]$, our equitability guarantees hold with a multiplicative factor of $(1+\eta)$ and a polylogarithmic additive term. That is,\footnote{For ease of exposition, in the introduction we state our approximate equitability guarantees for nonnegative set functions, although our results hold more generally for real-valued set functions.}
\begin{align}
f(E_i)\leq (1+\eta)f(E_j)+O\left(\frac{\lambda \ \log m\log n}{\eta}\right)
\qquad \text{for all }i,j\in[n].
\label{eq:complete-equitability}
\end{align}

A key idea underlying our approach is to first address the problem of partial division, which is of interest in its own right. In particular, we seek $n$ pairwise disjoint, equal-sized subsets $A_1,\ldots,A_n$ that (i) satisfy the given combinatorial constraint, (ii) are approximately equitable with respect to $f$, and (iii) together contain almost all the elements of $E$.\footnote{In the context of fair division, such a partial division can be viewed as achieving approximate equitability with bounded charity. This notion is also conceptually related to partial colorings in discrepancy theory.} At a high level, our main technical result establishes the existence of such subsets $A_1,\ldots,A_n$ whenever the given constraint is sufficiently accommodating, in the sense that a sufficiently large number of subsets of $E$ satisfy the constraint.

More formally, let $s$ be an integer slightly smaller than $m/n$, the size of each part in an equi-partition of $E$ into $n$ subsets. Write $t=m/n-s$ to denote the deficit relative to an equi-partition. We represent the given combinatorial constraint by the family $\mathcal F_s\subseteq\binom{E}{s}$ of all size-$s$ subsets of $E$ that satisfy the constraint.\footnote{For example, in the context of matroid rank, $\mathcal F_s$ consists of all size-$s$ subsets that have high rank.} We say that $\mathcal F_s$ is a \emph{large set family} with parameter $\kappa>0$ if $|\mathcal F_s|\geq(1-e^{-\kappa s})\binom{m}{s}$.

We establish that the largeness of $\mathcal F_s$ suffices for obtaining $n$ approximately equitable, pairwise disjoint subsets from $\mathcal F_s$. Specifically, we prove that, for a deficit $t=m/n-s \gtrsim \log m\log n/(\eta\kappa)$ and any large set family $\mathcal F_s$ with parameter $\kappa$, there exist $n$ pairwise disjoint, size-$s$ subsets $A_1,\ldots,A_n\in\mathcal F_s$ whose values under the given $\lambda$-Lipschitz set function $f$ differ by at most a multiplicative factor of $(1+\eta)$ and an additive term of $\lambda$. That is,
\begin{align}
f(A_i)\leq(1+\eta)f(A_j)+\lambda
\qquad \text{for all }i,j\in[n].
\label{eq:partial-equitability}
\end{align}
Hence, with a deficit $t=O(\log m\log n/(\eta\kappa))$, the partial division $\{A_1, \ldots, A_n\}$ leaves only $nt=O(n\log m\log n/(\eta\kappa))$ elements of $E$ unassigned (\Cref{thm:large-family-main}). 
 
We develop multiple instantiations of this result in standard combinatorial settings. We prove that, under appropriate parameter regimes, the $nt$ unassigned elements can be allocated among the subsets $A_1,\ldots,A_n$ to obtain a complete partition $E_1,\ldots,E_n$ of $E$ into equal-sized (or nearly equal-sized) subsets. Notably, these extensions preserve the given constraint and increase the additive term in the equitability guarantee from $\lambda$ (as in~\eqref{eq:partial-equitability}) to $O(\lambda\log m\log n/\eta)$. This establishes the approximate equitability guarantee stated in~\eqref{eq:complete-equitability} for complete partitions. \\

\noindent
\textbf{Cardinality guarantees} (\Cref{section:cardinality}). In discrete fair division, a well-studied objective is to achieve fairness while ensuring that the allocated bundles are (nearly) equal in size~\cite{suksompong2021constraints}. Such cardinality (balancedness) constraints have been studied under various fairness criteria, primarily for additive valuations; see, e.g.,~\cite{bu2023fair,BarmanEbadianLatifianShah2025}. For two agents ($n=2$) with arbitrary monotone valuations, balanced allocations that are envy-free up to one good (EF1) are known to exist~\cite{kyropoulou2020almost}. More recently, the results in~\cite{DupreLaTourIgarashi2026} imply that, for any prime-power number of parts $n$ and any $\lambda$-Lipschitz set function $f$, there exists a partition $(P_1,\ldots,P_n)$ whose part sizes differ by at most two and satisfy $|f(P_i)-f(P_j)|\leq 4\lambda$ for all $i,j\in[n]$. For $n=3$, the result of~\cite{DupreLaTour2026Balanced} provides a stronger guarantee: the part sizes differ by at most one, and $|f(P_i)-f(P_j)|\leq 2\lambda$ for all $i,j\in[3]$.

Complementing these results, we establish the existence of approximately equitable equi-partitions for an arbitrary number of parts $n$, albeit with a logarithmic additive term. Specifically, we take $\mathcal F_{\mathrm{bal}}$ to be the collection of all size-$s$ subsets. This is trivially a large set family, and hence our general result yields equal-sized subsets satisfying~\eqref{eq:partial-equitability}. In fact, for this particular family, we establish that an improved deficit of $t=O(\log m/\eta)$ suffices (\Cref{thm:main}). Extending these subsets to a complete equi-partition, we obtain an improved additive term of $O(\lambda\log m/\eta)$ (\Cref{thm:complete}).

Note that, in contrast to~\cite{DupreLaTourIgarashi2026}, our results hold for an arbitrary number of parts $n$, albeit with a weaker approximate equitability guarantee.

As an illustrative application of our cardinality guarantee, consider the problem of equitable graph partitioning studied in~\cite{BarmanVerma2026,HosseiniEtAl2026,HosseiniPathakZhou2026}. Given a graph $G$ with $m$ vertices and maximum degree $\Delta$, let $f(S)$ denote the cut value of a vertex subset $S$; that is, $f(S)$ is the number of edges of $G$ with exactly one endpoint in $S$. Since adding or removing a vertex changes the cut value by at most its degree, $f$ is a $\Delta$-Lipschitz set function.

The results of~\cite{HosseiniEtAl2026,HosseiniPathakZhou2026} guarantee partitions into nonempty vertex subsets whose cut values differ by at most $\Delta$, without requiring the parts to have equal cardinality. Our cardinality result addresses the additional requirement of equal part sizes. Specifically, we obtain that, for every $\eta\in(0,1]$, there exists an equi-partition $(E_1,\ldots,E_n)$ of the vertex set of $G$ satisfying
\[ f(E_i)\leq (1+\eta)f(E_j) + O\left(\frac{\Delta\log m}{\eta}\right) \qquad\text{for all } i,j\in[n]. \]

\noindent
\textbf{Matroid-rank guarantees} (\Cref{section:matroid}). 
Matroids provide an important and well-studied class of combinatorial constraints in discrete fair division. Here, the goal is to partition a set $E$ of indivisible items among $n$ agents in a fair manner, subject to the requirement that each agent receives an independent set of a given matroid; see, e.g.,~\cite{BiswasBarman2018,DrorEtAl2023,CooksonEtAl2025,CooksonShah2026,equbal2026fair}.

For any matroid $M$ of rank $r$ whose ground set $E$ can be partitioned into $n$ bases (i.e., an $n$-block matroid with $m=nr$ elements), we establish the existence of an equi-partition $(E_1,\ldots,E_n)$ of $E$ that (i) satisfies the approximate equitability guarantee~\eqref{eq:complete-equitability} and (ii) in which each part $E_i$ has rank at least $r/2$ (\Cref{thm:matroid-main}).\footnote{Note that the $n$-block assumption ensures that a partition into full-rank parts exists.} Hence, our result achieves approximate equitability while ensuring that each agent's bundle contains an independent set of size at least half the matroid rank.

As an illustrative corollary, suppose that $E$ is a set of indivisible items that are categorized into $r$ types, with exactly $n$ items of each type. Consider the partition matroid (expressing category constraints) in which a set is independent if it contains at most one item of each type. This is an $n$-block matroid of rank $r$. Our result therefore guarantees an approximately equitable allocation in which each agent receives exactly $r$ items from at least $r/2$ distinct types.
 
As another illustration, consider a set $E$ of $m=nr$ vectors in $\mathbb R^r$ that can be partitioned into $n$ bases of $\mathbb R^r$. Our result guarantees the existence of an approximately equitable partition $E_1, \ldots, E_n$ of these vectors into $n$ equal-size subsets, each spanning a subspace of dimension at least $r/2$. Here, equitability is with respect to an arbitrary Lipschitz set function $f$ defined over the subsets of vectors $S$. For instance, $f$ can be the (non-monotone) spectral discrepancy function of the form $f(S) = \left\|\sum_{v\in S} vv^\top - \frac{1}{n} \sum_{v\in E} vv^\top\right\|_{\mathrm{op}}$, motivated by the vector-partitioning formulations arising in the Kadison--Singer problem~\cite{MarcusSpielmanSrivastava2015,Weaver2004}.

\medskip 
We obtain the general matroid result by setting $s$ close to $m/n$ and showing that the family $\mathcal F_{\mathrm{rank}}$ of all size-$s$ subsets of $E$ with rank at least $r/2$ is large (\Cref{lem:rank-tail}). Our result for large set families then guarantees the existence of pairwise disjoint sets $A_1, \ldots, A_n \in \mathcal F_{\mathrm{rank}}$ that satisfy \eqref{eq:partial-equitability}. By distributing the 
unallocated elements equally among these sets, we then obtain the desired equi-partition $E_1,\ldots,E_n$.

Our result adds to recent work on matroid equitability. For binary additive functions, \cite{AkramiLiuRajVegh2026} establishes that the ground set of an $n$-block matroid can be partitioned into $n$ bases whose values differ by at most one. Extending this result to nonnegative additive functions, \cite{BercziLiuReisTarnawski2026} guarantees a partition into bases whose values differ by at most the maximum element value. Our result holds for arbitrary Lipschitz set functions, albeit with a relaxed rank requirement and a weaker equitability guarantee. \\

\noindent
\textbf{Fair clustering} (\Cref{section:clustering}). 
Given a set $E$ of data points and a family $\mathcal R$ of subsets of $E$ representing potentially overlapping demographic groups, a central representation requirement in fair clustering is to partition $E$ into clusters $E_1,\ldots,E_n$ that each reflect the demographic composition of $E$; see, e.g.,~\cite{ChierichettiEtAl2017,BeraEtAl2019}. Specifically, if a group $R\in\mathcal R$ constitutes an $\alpha$ fraction of $E$ (i.e., $|R|=\alpha|E|$), then it should constitute approximately the same fraction of each cluster: $|R\cap E_i|$ should be close to $\alpha|E_i|$ for every $i\in[n]$.

When $(E,\mathcal R)$ has bounded VC dimension, we establish the existence of an equi-partition $E_1,\ldots,E_n$ of $E$ that satisfies this representation requirement and is approximately equitable with respect to any Lipschitz cluster-cost function $f$ (\Cref{thm:representative-complete}).

The relevant observation here is that, for $s$ close to $|E|/n$, the family $\mathcal F_{\mathrm{rep}}$ of all size-$s$ subsets of $E$ that satisfy the representation requirement is large. Hence, applying our general result for large set families, we obtain approximately equitable clusters that satisfy the requirement.

Note that, while prior works on fair clustering seek to minimize the overall clustering cost subject to representation constraints, our objective is to obtain representative clusters with approximately equal costs. \\

\noindent
\textbf{Near-independent sets in bounded-degree graphs} (\Cref{section:coloring}). 
Another important setting in constrained fair division is the allocation of indivisible items with conflicts; see, e.g.,~\cite{ChiarelliEtAl2020,HummelHetland2022,ChiarelliKrncMilanicPferschyPivacSchauer2023,
BarmanViswanathan2026,Haviv2026,EqubalEtAl2026}. Here, the conflicts are captured by a graph $G$ whose vertex set $E$ corresponds to the indivisible items and whose edges represent pairs of conflicting items. The goal is to partition $E$ among $n$ agents in a fair manner while ensuring that each agent $i \in [n]$ receives an independent set $E_i$ of $G$. Hence, a complete allocation $E_1,\ldots,E_n$ that respects 
all conflicts corresponds to a proper $n$-coloring of $G$. Requiring, in addition, that the sets $E_i$ have (nearly) equal cardinalities connects this setting to the classical Hajnal--Szemer\'edi theorem~\cite{hajnal1970proof}. The theorem guarantees that, for any graph $G$, with maximum degree $\Delta$, and any integer $n\geq\Delta+1$, there exists a proper $n$-coloring of $G$ in which the sizes of any two color classes differ by at most one.

For any graph $G$ of maximum degree $\Delta$ and integer $n\geq 8\Delta/\varepsilon$,\footnote{By the Hajnal--Szemer\'edi theorem, this condition ensures that $G$ admits a proper $n$-coloring with equal-sized color classes.} we establish the existence of an approximately equitable partition $(E_1,\ldots,E_n)$ of the vertex set of $G$ that satisfies~\eqref{eq:complete-equitability} and in which each part $E_i$ contains an independent set of size at least $(1-\varepsilon)|E_i|$ (\Cref{thm:independence-complete}). Hence, our result achieves approximate equitability while ensuring that each agent's bundle can be made independent by removing at most an $\varepsilon$ fraction of its items.

We obtain this result by setting $s$ close to $m/n$ and showing that the family $\mathcal F_{\mathrm{ind}}$ of all size-$s$ vertex subsets that contain an independent set of size at least $(1-\varepsilon)s$ is large. Our result for large set families then guarantees the existence of pairwise disjoint sets $A_1,\ldots,A_n\in\mathcal F_{\mathrm{ind}}$ that satisfy \eqref{eq:partial-equitability}. We extend these sets to the desired partition $E_1,\ldots,E_n$ by allocating the remaining vertices without introducing any additional edges within the parts $E_i$'s.

Our result complements recent works on equitability under conflict constraints~\cite{BarmanViswanathan2026,Haviv2026}, which focus on additive functions. By contrast, our result holds for arbitrary Lipschitz functions, albeit with a relaxed independence requirement and a weaker equitability guarantee.

We also note that the relaxed independence requirement in our work is in line with~\cite{YonedaYoneda2026}, which addresses fair division with soft conflicts. In this prior work, conflicting items may be allocated to the same agent, and the objective is to obtain fair allocations while keeping the total number of conflict violations small. By contrast, our guarantee pertains to each individual bundle: all but an $\varepsilon$ fraction of its items form an independent set. \\

\noindent
\textbf{Knapsack constraints} (\Cref{section:knapsack}).
Knapsack constraints arise naturally in fair division settings in which agents have limited budgets or capacities. Here, each indivisible item has an associated weight (e.g., its size or cost), and the total weight of the items allocated to an agent must not exceed a given bound (knapsack capacity). Fair allocations under such constraints, and more generally under generalized assignment constraints, have been studied in the context of 
various fairness criteria; see, e.g.,~\cite{WuEtAl2021,BarmanKhanShyamSreenivas2023,LimTeh2026}.

We consider a ground set $E$ of items with nonnegative weights and seek an approximately equitable partition $E_1, \ldots, E_n$ in which the total weight of each agent's bundle $E_i$ does not substantially exceed the average weight per agent, $w(E)/n$. Assuming that no item has a disproportionately large weight relative to the average item weight, $w(E)/m$, we establish, under an appropriate parameter regime, the existence of an equi-partition $(E_1,\ldots,E_n)$ of $E$ satisfying the approximate equitability guarantee~\eqref{eq:complete-equitability} and the weight bound $w(E_i)\leq (1+\varepsilon)w(E)/n$ for every $i\in[n]$ (\Cref{thm:knapsack-complete}).

We obtain this result by setting $s$ close to $m/n$ and showing that the family $\mathcal F_{\mathrm{knap}}$ of all size-$s$ subsets of $E$ with weight at most $(1+\varepsilon/2)w(E)/n$ is large. Our general result for large set families then guarantees the existence of $n$ pairwise disjoint subsets $A_1,\ldots,A_n\in\mathcal F_{\mathrm{knap}}$ satisfying~\eqref{eq:partial-equitability}. Finally, we distribute the unallocated items evenly among the subsets $A_1,\ldots,A_n$ without exceeding the weight threshold $(1+\varepsilon)w(E)/n$, thereby obtaining the desired equi-partition $E_1,\ldots,E_n$.

\bigskip

The above-mentioned results address a broad range of combinatorial constraints that have largely been studied separately in prior work. This unified treatment highlights the versatility of our framework. Furthermore, our approach allows us to address multiple combinatorial constraints simultaneously. In particular, if $\mathcal F_1,\ldots,\mathcal F_\ell$ are large set families of size-$s$ subsets, each with parameter $\kappa$, then their intersection $\bigcap_{i=1}^{\ell}\mathcal F_i$ is itself a large set family with parameter $\widehat\kappa=\kappa-\frac{\log\ell}{s}$. Hence, for $s$ sufficiently large relative to $(\log\ell)/\kappa$, our framework extends to settings such as intersections of matroids and multidimensional knapsack constraints.

\subsection{Our Techniques}
We obtain our results by establishing a connection between approximate equitability and the chromatic numbers of Kneser hypergraphs. For a set family $\mathcal F_s\subseteq\binom{E}{s}$, the Kneser hypergraph $\mathrm{KG}^n(\mathcal F_s)$ is an $n$-uniform hypergraph whose vertices are the sets in $\mathcal F_s$ and whose hyperedges correspond to collections of $n$ pairwise disjoint sets in $\mathcal F_s$; see, e.g.,~\cite[Section~6.7]{Matousek2003}. That is, $\{S_1,\ldots,S_n\}$ is a hyperedge iff the sets $S_1, \ldots, S_n \in \mathcal F_s$ are pairwise disjoint. The chromatic number 
$\chi(\mathrm{KG}^n(\mathcal F_s))$ is the minimum number of colors needed to color the vertices such that no hyperedge is monochromatic, i.e., no $n$ pairwise disjoint sets in $\mathcal F_s$ receive the same color. In particular, any coloring of the vertices that uses fewer than $\chi(\mathrm{KG}^n(\mathcal F_s))$ colors cannot be proper and must contain a monochromatic hyperedge.

With $\mathcal F_s$ representing the given combinatorial constraint, the idea is to color the sets $S\in\mathcal F_s$ according to their values under the $\lambda$-Lipschitz set function $f$. Note that the Lipschitz property of $f$, along with $f(\varnothing)=0$, ensures that all function values $f(S)$ lie in the interval $[0,m\lambda]$.\footnote{As mentioned previously, for ease of exposition, in the introduction we focus on nonnegative set functions.} We partition this range into $O(\eta^{-1}\log m)$ intervals: $[0,\lambda]$ and $\left((1+\eta)^{a-1}\lambda,(1+\eta)^a\lambda\right]$, for $a=1,\ldots,\lceil\log_{1+\eta}m\rceil$. Indeed, any two function values in the same interval satisfy the desired approximate equitability guarantee \eqref{eq:partial-equitability}.

Next, we associate a distinct color with each interval and color each set $S\in\mathcal F_s$ according to the interval containing its value $f(S)$. Let $\nu$ denote the resulting coloring, which uses $O(\eta^{-1}\log m)$ colors. Hence, the task of finding $n$ pairwise disjoint, approximately equitable sets in $\mathcal F_s$ reduces to finding a monochromatic hyperedge in $\mathrm{KG}^n(\mathcal F_s)$ 
under the value-based coloring $\nu$. Such a hyperedge necessarily exists if $\chi(\mathrm{KG}^n(\mathcal F_s))$ exceeds the number of colors used by $\nu$. Therefore, it suffices to establish a lower bound of $\Omega(\eta^{-1}\log m)$ on $\chi(\mathrm{KG}^n(\mathcal F_s))$.

Establishing chromatic lower bounds for Kneser hypergraphs on large set families is a key technical contribution of the current work.\footnote{Recall that a set family 
$\mathcal F_s\subseteq\binom{E}{s}$ is said to be large, with parameter $\kappa >0$, if $|\mathcal F_s|\geq(1-e^{-\kappa s})\binom{m}{s}$.} 
To this end, we first consider the standard Kneser hypergraph $\mathrm{KG}^n(m,s)$, whose vertices are all size-$s$ subsets of $E$ and whose hyperedges are all collections $\{S_1,\ldots,S_n\}$ of $n$ pairwise disjoint size-$s$ subsets $S_1, \ldots, S_n \subset E$. The classical Alon--Frankl--Lov\'asz theorem~\cite{AlonFranklLovasz1986} guarantees that the chromatic number of this hypergraph satisfies $\chi(\mathrm{KG}^n(m,s))\geq t+1$, where $t=m/n-s$ is the deficit in the size $s$ of the considered subsets relative to an equi-partition. Thus, when the set family consists of all size-$s$ subsets of $E$, the deficit $t$ directly controls the lower bound on the chromatic number.

Building upon this theorem, we prove an analogous bound for any large set family $\mathcal F_s$ with parameter $\kappa$ (\Cref{thm:restricted-afl}):
\begin{align}
\chi(\mathrm{KG}^n(\mathcal F_s)) \geq \frac{\kappa}{7\log n}(t+1) \label{ineq:chi-lb}
\end{align}
Beyond its applications to approximate equitability, this chromatic lower bound may be of independent interest: it shows that the linear dependence on the deficit $t$ is preserved even when we restrict attention to a large set family, without any assumptions on the family other than its size.  

We establish the bound \eqref{ineq:chi-lb} by first showing that there exists a collection of $L=O(\kappa^{-1}\log n)$ permutations $\pi_1,\ldots,\pi_L$ of the ground set $E$ such that every size-$s$ subset $X\subseteq E$ is mapped into $\mathcal F_s$ by at least one of these permutations, i.e., $\pi_\ell(X) = \left\{\pi_\ell(x) \right\}_{x \in X} \in \mathcal F_s$ for some $\ell \in[L]$. Next, we consider a proper coloring $\varphi$ of $\mathrm{KG}^n(\mathcal F_s)$ that uses exactly $\chi(\mathrm{KG}^n(\mathcal F_s))$ colors; in particular, no hyperedge of $\mathrm{KG}^n(\mathcal F_s)$ is monochromatic under $\varphi$. Using the fact that permutations preserve disjointness, we extend $\varphi$ to a proper coloring of the standard Kneser hypergraph $\mathrm{KG}^n(m,s)$. This extension increases the number of colors by at most a factor of $7\kappa^{-1}\log n$. Consequently, we obtain a proper coloring of $\mathrm{KG}^n(m,s)$ that uses at most $7\kappa^{-1}\log n \cdot \chi(\mathrm{KG}^n(\mathcal F_s))$ colors. Hence, invoking the Alon--Frankl--Lov\'asz theorem, we obtain the desired chromatic lower bound:
\[7\kappa^{-1}\log n \cdot \chi(\mathrm{KG}^n(\mathcal F_s)) \geq \chi(\mathrm{KG}^n(m,s)) \geq t+1.\]

Thus, the lower bound on the chromatic number depends linearly on the deficit $t$. In particular, for $t \gtrsim \log m\log n/(\eta\kappa)$, the chromatic number of $\mathrm{KG}^n(\mathcal F_s)$ exceeds the number of colors ($O(\eta^{-1}\log m)$) used by the value-based coloring $\nu$. Therefore, for an appropriate deficit $t$ (equivalently, an $s$ that is slightly smaller than $m/n$), $\nu$ cannot be a proper coloring of $\mathrm{KG}^n(\mathcal F_s)$ and there must exist a monochromatic hyperedge under $\nu$. As noted previously, such a hyperedge gives us $n$ pairwise disjoint, size-$s$ sets $A_1,\ldots,A_n\in\mathcal F_s$ that are approximately equitable, with only $m-ns=nt$ elements remaining unallocated. This establishes our central approximate equitability result (\Cref{thm:large-family-main}).

\subsection{Additional Related Work}
Chromatic bounds for Kneser graphs have been used to establish fairness guarantees specifically under cardinality constraints~\cite{kyropoulou2020almost,alipour2026balanced}. In particular,~\cite{alipour2026balanced} establishes the existence of equal-sized allocations that are fair for two groups---i.e., for $n=2$---that contain at most five and nine agents, respectively.

By contrast, the current work develops techniques based on Kneser \emph{hypergraphs}. We also develop novel chromatic bounds for their induced subhypergraphs and addresses approximate equitability among an arbitrary number $n$ of subsets. Furthermore, while the colorings in these prior works are based on agents' envy-freeness with respect to individual subsets, we rely on a value-based coloring that captures approximate equitability.

Generalizations of the Alon--Frankl--Lov\'asz theorem are also known. These generalizations provide lower bounds on the chromatic numbers of Kneser hypergraphs in terms of combinatorial parameters of the underlying set families. These include the colorability defect and its variants~\cite{Kriz2000,AbyaziSaniAlishahi2018}, as well as the alternation number~\cite{AlishahiHajiabolhassan2015}. However, estimating these parameters for the set families arising in our applications appears challenging. In fact, large set families can have zero colorability defect; see \Cref{appendix:col-def} for an example. By contrast, our chromatic lower bound relies only on the size of the underlying set family. This enables us to apply our bound across diverse settings by establishing that the corresponding set families are large. 
%For instance, even for the family $\mathcal F_{\mathrm{rank}}$ corresponding to matroid-rank constraints, it is not clear how to derive any applicable estimate of the colorability defect or the alternation number.

Recent discrepancy results apply specifically when the number of parts $n$ is prime or a prime power and imply the existence of approximately equitable partitions for Lipschitz set functions~\cite{HollenderManurangsiMekaSuksompong2025,DupreLaTourFujii2025}. Including the cardinality function among the functions to be balanced also yields parts of approximately equal size. These discrepancy results do not, however, by themselves ensure that the parts satisfy additional combinatorial constraints. We also extend our partial division result to establish simultaneous approximate equitability for multiple set functions (\Cref{thm:simultaneous}); this result can be viewed as a discrepancy bound.

%% and extend our results to simultaneous approximate equitability with respect to multiple set functions (\Cref{thm:simultaneous}).

\section{Notation and Preliminaries}
Throughout, we consider the problem of equitably partitioning a ground set $E$ of $m$ elements into $n$ subsets $E_1,\ldots,E_n$ of (nearly) equal size. Equitability is with respect to set functions $f:2^E\to\mathbb R$ that are $\lambda$-Lipschitz, i.e., $|f(S\cup\{e\})-f(S)|\leq\lambda$ for every subset $S\subseteq E$ and element $e\in E$.

A key step in our approach is to first address partial division of $E$ into equal-size, pairwise disjoint subsets $A_1,\ldots,A_n$ that together contain almost all elements of $E$. For multiple well-studied combinatorial constraints, we show that the resulting partial divisions $(A_1,\ldots,A_n)$ can be extended to the desired complete partitions $(E_1,\ldots,E_n)$. For ease of exposition, we will, throughout, assume that $n$ divides $m$.

Specifically, for a chosen nonnegative integer $t<m/n$, we seek subsets $A_i$ of common size $s=m/n-t$. Thus, $t$ denotes the deficit in the size of each subset $A_i$ relative to a part in an equi-partition of $E$, and exactly $nt$ elements remain unassigned. When $n$ does not divide $m$, we instead set $s=\lfloor m/n\rfloor-t$ and obtain analogous guarantees.

\subsection{Kneser Hypergraphs and Chromatic Numbers}
For integers $n\geq2$ and $m\geq ns\geq n$, the $n$-uniform Kneser hypergraph $\mathrm{KG}^n(m,s)$ has all size-$s$ subsets of $E$ as its vertices and all collections of $n$ pairwise disjoint size-$s$ subsets as its hyperedges. In particular, the edge set of $\mathrm{KG}^n(m,s)$ is
\[\left\{ \{S_1,\ldots,S_n\} : S_i\in\binom{E}{s}\text{ for all }i\in[n],\quad S_i\cap S_j=\varnothing\text{ for }i\neq j \right\}. \]

The chromatic number $\chi(H)$ of a hypergraph $H$ is the minimum number of colors needed to color its vertices so that no hyperedge is monochromatic. The following classical theorem gives the exact chromatic number of standard Kneser hypergraphs.

\begin{theorem}[Alon--Frankl--Lov\'asz~\cite{AlonFranklLovasz1986}]
\label{thm:afl}
For integers $n\geq2$ and $m\geq ns\geq n$, the chromatic number of the $n$-uniform Kneser hypergraph $\mathrm{KG}^n(m,s)$ satisfies
\[\chi(\mathrm{KG}^n(m,s)) =\left\lceil\frac{m-n(s-1)}{n-1}\right\rceil. \]
\end{theorem}
Note that with $t =m/n-s$, the Alon--Frankl--Lov\'asz  theorem implies \(\chi(\mathrm{KG}^n(m,s)) =\left\lceil\frac{n(t+1)}{n-1}\right\rceil \geq t+1.\) Thus, the lower bound on the chromatic number depends linearly on the deficit $t$.

\subsection{Large Set Families and Their Kneser Hypergraphs} 
To address combinatorial constraints, we focus on set families $\mathcal F_s \subseteq \binom{E}{s}$ and consider the Kneser hypergraphs induced by them. In particular, we focus on families $\mathcal F_s$ that are large in the following sense: 
\begin{definition}[Large Set Family]
A set family $\mathcal F_s\subseteq\binom{E}{s}$ is said to be large with parameter $\kappa > 0$ if
\begin{align}
|\mathcal F_s|\geq (1-e^{-\kappa s})\binom{m}{s}.
\label{eq:large-family}
\end{align}
\end{definition}
\smallskip

\paragraph{Remark.}
Throughout, we consider $s=\Theta(m/n)$, hence $\binom{m}{s} = \exp(s(\log n+O(1)))$. Also, note that for any proper large set family $\mathcal F_s\subsetneq\binom{E}{s}$, condition~\eqref{eq:large-family} implies $1\leq\binom{m}{s}-|\mathcal F_s| \leq e^{-\kappa s}\binom{m}{s}$, and hence $\kappa\leq\frac{1}{s}\log\binom{m}{s} = \log n+O(1)$. In all our applications, the largeness parameter satisfies $0<\kappa\leq\log n$. In particular, this upper bound applies to all our results involving $\kappa$; for ease of exposition, we do not repeat it explicitly.

\paragraph{Kneser Hypergraph.} 
For a set family $\mathcal F_s\subseteq\binom{E}{s}$, let $\mathrm{KG}^n(\mathcal F_s)$ denote the $n$-uniform hypergraph whose vertices are the sets in $\mathcal F_s$ and whose hyperedges are all collections of $n$ pairwise disjoint sets in $\mathcal F_s$. Equivalently, $\mathrm{KG}^n(\mathcal F_s)$ is the subhypergraph of the standard Kneser hypergraph $\mathrm{KG}^n(m,s)$ induced by 
$\mathcal F_s$.

\section{Equitable Partitions with Cardinality Guarantees}
\label{section:cardinality}
We first show that approximate equitability and balancedness in terms of cardinalities can be achieved simultaneously. To this end, we establish the existence of approximately equitable partial divisions $(A_1,\ldots,A_n)$ into equal-sized subsets that together contain almost all elements of the ground set (\Cref{thm:main}). We then extend these partial divisions to complete partitions $(E_1,\ldots,E_n)$ with equal-sized parts (\Cref{thm:complete}).
 
\subsection{Balanced Partial Divisions}

\begin{theorem}\label{thm:main}
Let $E$ be a ground set of $m\geq2$ elements, and let $n\geq2$ and $0<\eta\leq1$. Let $f:2^E\to\mathbb R$ be a  $\lambda$-Lipschitz set function with $f(\varnothing)=0$. Set $t=\lceil7\log_{1+\eta}m\rceil$. Then, there exist pairwise disjoint, equal-size sets $A_1,\ldots,A_n\subseteq E$ such that at least one of the following holds:
\begin{enumerate}
\item $|f(A_i)-f(A_j)|\leq\lambda$ for all $i,j\in[n]$.
\item $f(A_i)>0$ for every $i\in[n]$, and 
$f(A_i)\leq(1+\eta)f(A_j)$ for all $i,j\in[n]$.
\item $f(A_i)<0$ for every $i\in[n]$, and 
$f(A_i)\geq(1+\eta)f(A_j)$ for all $i,j\in[n]$.
\end{enumerate}
Furthermore, at most $nt=O(n\log m/\eta)$ elements remain  unassigned, i.e., $\left|E\setminus\bigcup_{i=1}^n A_i\right|\leq nt$.
\end{theorem}

\begin{proof}
If $m\leq nt$, set $A_i=\varnothing$ for every $i\in[n]$. The first equitability guarantee holds trivially, and at most $nt$ elements remain unassigned.

We henceforth assume $m>nt$ and set $s=m/n-t\geq1$.\footnote{Recall the standing assumption that $n$ divides $m$.} Since $f$ is $\lambda$-Lipschitz and satisfies $f(\varnothing)=0$, we have $|f(S)|\leq\lambda|S|\leq m\lambda$ for every subset $S\subseteq E$. We partition the range $[-m\lambda,m\lambda]$ into the interval $[-\lambda/2,\lambda/2]$ and, for each $a=1,\ldots,\lceil\log_{1+\eta}(2m)\rceil$, the intervals
\[\left((1+\eta)^{a-1}\frac{\lambda}{2},\, (1+\eta)^a\frac{\lambda}{2}\right] \qquad\text{and}\qquad \left[-(1+\eta)^a\frac{\lambda}{2},\,-(1+\eta)^{a-1}\frac{\lambda}{2}\right). \]
Since $m\geq2$ and $0<\eta\leq1$, the number of intervals is at most $1+2\lceil\log_{1+\eta}(2m)\rceil \leq4\log_{1+\eta}m+3\leq7\log_{1+\eta}m$.

Now, color every subset $S\in\binom{E}{s}$ according to the interval containing $f(S)$. This coloring uses at most $t = \lceil7\log_{1+\eta}m\rceil$ colors. Values in the interval $[-\lambda/2,\lambda/2]$ differ by at most $\lambda$. Values in any positive interval are positive and within a factor of $(1+\eta)$ of each other, while values in any negative interval are negative and their magnitudes are within a factor of $(1+\eta)$ of each other. 

By the choice of $s$, we have $m-ns=nt$. Thus, the Alon--Frankl--Lov\'asz theorem yields
\[\chi(\mathrm{KG}^n(m,s)) =\left\lceil\frac{m-n(s-1)}{n-1}\right\rceil =\left\lceil\frac{nt+n}{n-1}\right\rceil>t. \]

Hence, the value-based coloring is not proper and admits a monochromatic hyperedge. That is, there exist $n$ pairwise disjoint sets $A_1,\ldots,A_n\in\binom{E}{s}$ of the same color. By construction, the values $f(A_1),\ldots,f(A_n)$ belong to the same interval and, hence, satisfy at least one of the three stated equitability guarantees.

Finally, we note that $m-ns=nt$ elements remain unassigned. The choice of $t$ ensures that $nt=O(n\log m/\eta)$. This completes the proof.
\end{proof}

\subsection{Balanced Complete Partitions}

\begin{theorem}\label{thm:complete}
Let $E$ be a ground set of $m\geq2$ elements, and let $n\geq2$ and $0<\eta\leq1$. Let $f:2^{E}\to\mathbb R$ be a $\lambda$-Lipschitz set function with $f(\varnothing)=0$. Then, there exists a (complete) partition $(E_1,\ldots,E_n)$ of $E$ such that $|E_i|=m/n$ for every $i\in[n]$ and 
\[|f(E_i)-f(E_j)|\leq\eta|f(E_j)| + b\lambda\frac{\log m}{\eta} \qquad\text{for all }i,j\in[n], \]
where $b > 0$ is an absolute constant.
\end{theorem}

\begin{proof}
Set $t=\lceil7\log_{1+\eta}m\rceil$. We consider two cases.

\noindent
\emph{Case ({\rm I}): $m \geq nt$.}
Let $A_1,\ldots,A_n$ be the equal-size sets obtained from Theorem~\ref{thm:main}, leaving at most $nt$ elements unassigned. Distribute the remaining elements equally among the $A_i$ to obtain an equi-partition $(E_1,\ldots,E_n)$ of $E$. Each set receives at most $t$ additional elements.

In each of the three cases of Theorem~\ref{thm:main}, we have $|f(A_i)-f(A_j)|\leq\eta|f(A_j)|+\lambda$ for all $i,j\in[n]$. Indeed, this inequality holds in the additive case, while in either multiplicative case, the difference between the values is at most $\eta\min\{|f(A_i)|,|f(A_j)|\}$.

By Lipschitzness, $|f(E_i)-f(A_i)| \leq \lambda t$ for every $i\in[n]$. Consequently, for all $i,j\in[n]$,
\begin{align*}
|f(E_i)-f(E_j)|
&\leq |f(A_i)-f(A_j)|+2\lambda t\\
&\leq \eta|f(A_j)|+\lambda+2\lambda t\\
&\leq \eta|f(E_j)|+\eta\lambda t+\lambda+2\lambda t\\
&\leq \eta|f(E_j)|+4\lambda t \tag{since $\eta\leq1$ and $t\geq1$}
\end{align*}

\noindent
\emph{Case ({\rm II}): $m<nt$.}
In this case, distribute the elements of $E$ evenly among $E_1,\ldots,E_n$. Then $|E_i|=m/n<t$ for every $i\in[n]$.
Since $f(\varnothing)=0$ and $f$ is $\lambda$-Lipschitz, 
\[|f(E_i)-f(E_j)| \leq |f(E_i)|+|f(E_j)| \leq\lambda(|E_i|+|E_j|) \leq2\lambda t\leq4\lambda t. \]

Thus, in both cases, we obtain a partition $(E_1,\ldots,E_n)$ satisfying the desired cardinality guarantee and $|f(E_i)-f(E_j)|\leq\eta|f(E_j)|+ 4\lambda t$ for all $i,j\in[n]$. The choice of $t$ ensures that 
the additive term in the approximate equitability guarantee is at most $b\lambda\log m/\eta$, for an absolute constant $b$. This completes the proof.
\end{proof}

\section{Equitable Partitions from Large Set Families}
Throughout this section, we work with the following parameter regime: 
\begin{align}
n\geq2,\qquad n\mid m,\qquad 0 \leq t \leq \frac{m}{10n}, \qquad s=\frac{m}{n}-t\geq1 \label{eq:parameter-regime}
\end{align} 
In particular, $s=\Theta(m/n)$.

Recall that a set family $\mathcal F_s\subseteq\binom{E}{s}$ is said to be large with parameter $\kappa > 0$ if its cardinality satisfies~\eqref{eq:large-family}, i.e., $|\mathcal F_s|\geq(1-e^{-\kappa s})\binom{m}{s}$. Also, $\mathrm{KG}^n(\mathcal F_s)$ denotes the Kneser hypergraph on $\mathcal F_s$, i.e., the subhypergraph of the standard Kneser hypergraph $\mathrm{KG}^n(m,s)$ induced 
by $\mathcal F_s$.

We show that the cardinality condition~\eqref{eq:large-family} alone ensures that restricting $\mathrm{KG}^n(m,s)$ to $\mathcal F_s$ reduces its chromatic number by at most a factor of $O(\kappa^{-1}\log n)$ (\Cref{thm:restricted-afl}). We apply this bound to obtain approximate equitability for a single function (\Cref{thm:large-family-main}) and simultaneous approximate equitability for multiple functions (\Cref{thm:simultaneous}).

\subsection{Mapping Subsets into $\mathcal F_s$ via Permutations}

\begin{lemma}\label{lem:permutation-cover}
Let $m,n,s,t$ satisfy~\eqref{eq:parameter-regime} and let $\mathcal F_s\subseteq\binom{E}{s}$ be a large set family with parameter $\kappa$.  Then, there exist permutations $\pi_1,\ldots,\pi_L$ of $E$, with $L\leq (7/\kappa)\log n$, such that, for every $S\in\binom{E}{s}$, there exists an index $\ell\in[L]$ with $\pi_\ell(S)\in\mathcal F_s$.
\end{lemma}

\begin{proof}
We draw $L=\lfloor7\kappa^{-1}\log n\rfloor$ permutations $\pi_1,\ldots,\pi_L$ of $E$ independently and uniformly at random. For each fixed \(S\in\binom{E}{s}\), the image \(\pi_\ell(S) \coloneqq \{\pi_\ell(x):x\in S\}\) is uniformly distributed over \(\binom{E}{s}\). Hence, by~\eqref{eq:large-family} and independence, 
\[\Pr \left\{\pi_\ell(S)\notin\mathcal F_s \text{ for all }\ell\in[L] \right\} \leq e^{-\kappa sL}.\]

Since $s\geq 9m/(10n)$, we have $\binom{m}{s}\leq(em/s)^s\leq(2en)^s$. Thus, by a union bound, the probability that there exists a size-$s$ subset $S$ with $\pi_\ell(S)\notin\mathcal F_s$ for all $\ell\in[L]$ is at most
\[\Pr \left\{ \exists S \in \binom{E}{s} : \pi_\ell(S)\notin\mathcal F_s \text{ for all }\ell\in[L] \right\} \leq \binom{m}{s}e^{-\kappa sL} \leq \exp\bigl(s(\log(2en)-\kappa L)\bigr)<1. \]
The last inequality holds since $\kappa L\geq7\log n-\kappa\geq6\log n>\log(2en)$; recall that $\kappa\leq\log n$ and $n\geq2$.

Therefore, the desired $L$ permutations exist. The lemma stands proved. 
\end{proof}

\subsection{Chromatic Bounds for Kneser Hypergraphs on Large Set Families}

The permutations guaranteed by Lemma~\ref{lem:permutation-cover} enable us to extend any proper coloring of $\mathrm{KG}^n(\mathcal F_s)$ into a proper coloring of the standard Kneser hypergraph $\mathrm{KG}^n(m,s)$, while increasing the number of colors by at most an $O(\kappa^{-1}\log n)$ factor. Combining this construction with the Alon--Frankl--Lov\'asz theorem (\Cref{thm:afl}) gives us a lower bound on the chromatic number of $\mathrm{KG}^n(\mathcal F_s)$.

\begin{theorem}\label{thm:restricted-afl}
Let $m,n,s,t$ satisfy~\eqref{eq:parameter-regime} and let $\mathcal F_s\subseteq\binom{E}{s}$ be a large set family with parameter $\kappa$. Then,
\[\chi(\mathrm{KG}^n(\mathcal F_s)) \geq \frac{\kappa}{7\log n}\chi(\mathrm{KG}^n(m,s)) = \frac{\kappa}{7\log n} \left\lceil\frac{n(t+1)}{n-1}\right\rceil. \]
\end{theorem}

\begin{proof}
Let $q=\chi(\mathrm{KG}^n(\mathcal F_s))$, and fix a proper coloring $\varphi:\mathcal F_s \to [q]$ of $\mathrm{KG}^n(\mathcal F_s)$. Let $\pi_1,\ldots,\pi_L$ be the permutations guaranteed
by Lemma~\ref{lem:permutation-cover}, with $L\leq (7/\kappa)\log n$. In particular, for every size-$s$ subset $S\subseteq E$, at least one $\pi_\ell(S)$ belongs to $\mathcal F_s$.

We construct a coloring of the standard Kneser hypergraph $\mathrm{KG}^n(m,s)$. For each size-$s$ subset $S\subseteq E$, choose an index $\ell(S) \in [L]$ such that $\pi_{\ell(S)}(S) \in \mathcal F_s$, and assign $S$ the color 
\[\bigl(\ell(S),\,\varphi(\pi_{\ell(S)}(S))\bigr).\]
This coloring uses at most $Lq$ colors.

We claim that the coloring is proper. Assume, towards a contradiction, that $S_1,\ldots,S_n$ are pairwise disjoint size-$s$ subsets with the same color $(\ell,a)$. Since $\pi_\ell$ is a permutation,
the sets $\pi_\ell(S_1),\ldots, \pi_\ell(S_n)$ are also pairwise disjoint. Moreover, all these images belong to $\mathcal F_s$ and have color $a$ under $\varphi$. They therefore form a monochromatic
hyperedge of $\mathrm{KG}^n(\mathcal F_s)$, contradicting the properness of $\varphi$. Consequently,
\[ \chi\bigl(\mathrm{KG}^n(m,s)\bigr) \leq L \ \chi\bigl(\mathrm{KG}^n(\mathcal F_s)\bigr).\]

By the Alon--Frankl--Lov\'asz theorem (Theorem~\ref{thm:afl}) and $s=m/n-t$, we obtain 
\[\chi\bigl(\mathrm{KG}^n(m,s)\bigr) =\left\lceil\frac{m-n(s-1)}{n-1}\right\rceil =\left\lceil\frac{n(t+1)}{n-1}\right\rceil. \]
Combining the two inequalities and using $L\leq (7/\kappa)\log n$ proves the theorem.
\end{proof}

\subsection{Equitable Partial Divisions from Large Set Families}
This sections establishes our central result on the existence of approximate equitable partial divisions.

\begin{theorem}\label{thm:large-family-main}
Let $m,n,s,t$ satisfy~\eqref{eq:parameter-regime} and let $0<\eta\leq1$. Let $f: 2^E \to \mathbb R$ be a $\lambda$-Lipschitz set function with $f(\varnothing)=0$. Let $\mathcal F_s\subseteq\binom{E}{s}$ be a large set family with parameter $\kappa$, and suppose $t=\lceil (K/\kappa)\log n\cdot\log_{1+\eta}m\rceil$, where $K\geq49$ is an absolute constant. Then, there exist pairwise disjoint sets $A_1,\ldots,A_n \in \mathcal F_s$ 
such that at least one of the following holds:  
\begin{enumerate}
\item $|f(A_i)-f(A_j)|\leq\lambda$ for all $i,j\in[n]$.
\item $f(A_i)>0$ for every $i\in[n]$, and $f(A_i)\leq(1+\eta)f(A_j)$ for all $i,j\in[n]$.
\item $f(A_i)<0$ for every $i\in[n]$, and $f(A_i)\geq(1+\eta)f(A_j)$ for all $i,j\in[n]$.
\end{enumerate}
In particular, each $A_i$ is of size $s = m/n -t$, and exactly $nt=O\left(\frac{n\log n\log m}{\kappa\eta}\right)$ elements remain unassigned.
\end{theorem}

\begin{proof}
Since $f$ is $\lambda$-Lipschitz and satisfies $f(\varnothing)=0$, we have $|f(S)|\leq\lambda|S|\leq m\lambda$ for every subset $S\subseteq E$. We partition the range $[-m\lambda,m\lambda]$ into the interval 
$[-\lambda/2,\lambda/2]$ and, for each $a=1,\ldots,\lceil\log_{1+\eta}(2m)\rceil$, the intervals
\[\left((1+\eta)^{a-1}\frac{\lambda}{2},\, (1+\eta)^a\frac{\lambda}{2}\right] \qquad \text{and} \qquad \left[-(1+\eta)^a\frac{\lambda}{2},\, -(1+\eta)^{a-1}\frac{\lambda}{2}\right).\]
Since $m\geq2$ and $0<\eta\leq1$, the number of intervals is at most $1+2\lceil\log_{1+\eta}(2m)\rceil \leq4\log_{1+\eta}m+3\leq7\log_{1+\eta}m$.

Now, color each set $S\in\mathcal F_s$ according to the interval containing $f(S)$. This coloring uses at most $7\log_{1+\eta}m$ colors. Note that values in the interval $[-\lambda/2,\lambda/2]$ differ by at most $\lambda$. Values in any positive interval are positive and within a factor of $(1+\eta)$ of each other, while values in any negative interval are negative and their magnitudes are within a factor of $(1+\eta)$ of each other.

By Theorem~\ref{thm:restricted-afl}, with $K\geq49$, we have
\[\chi(\mathrm{KG}^n(\mathcal F_s)) \geq\frac{\kappa}{7\log n} \left\lceil\frac{n(t+1)}{n-1}\right\rceil > \frac{\kappa t}{7\log n} \geq 7\log_{1+\eta} m. \]

Hence, the value-based coloring is not proper and admits a monochromatic hyperedge. That is, there exist $n$ pairwise disjoint sets $A_1, \ldots, A_n \in \mathcal F_s$ of the same color. 
By construction, the values $f(A_1),\ldots,f(A_n)$ belong to the same interval and, hence, satisfy at least one of the three stated approximate equitability guarantees.

Finally, since each $A_i$ is of size $s$, exactly $m-ns=nt =O(n\log n\log m/(\kappa\eta))$ elements remain unassigned. The theorem stands proved. 
\end{proof}

\subsection{Simultaneous Equitability for Multiple Functions}
In this section we extend \Cref{thm:large-family-main} to establish simultaneous approximate equitability for multiple set functions.

\begin{theorem}\label{thm:simultaneous}
Let $m,n,s,t$ satisfy~\eqref{eq:parameter-regime}, and let $d\geq1$ and $0<\eta\leq1$. Let $\mathcal F_s\subseteq\binom{E}{s}$ be a large set family with parameter $\kappa$, and let $f_1,\ldots,f_d:2^E\to\mathbb R$ be $\lambda$-Lipschitz functions with $f_\ell(\varnothing)=0$ for every $\ell\in[d]$. Set $q=\lceil7\log_{1+\eta}m\rceil$, and suppose
\[
t=\left\lceil\frac{7\log n}{\kappa}\,q^d\right\rceil.
\]
Then, there exist pairwise disjoint sets $A_1,\ldots,A_n\in\mathcal F_s$ such that, for each $\ell\in[d]$, at least one of the following holds:
\begin{enumerate}
\item $|f_\ell(A_i)-f_\ell(A_j)|\leq\lambda$ for all $i,j\in[n]$.
\item $f_\ell(A_i)>0$ for every $i\in[n]$, and $f_\ell(A_i)\leq(1+\eta)f_\ell(A_j)$ for all $i,j\in[n]$.
\item $f_\ell(A_i)<0$ for every $i\in[n]$, and $f_\ell(A_i)\geq(1+\eta)f_\ell(A_j)$ for all $i,j\in[n]$.
\end{enumerate}
In particular, each $A_i$ has size $s=m/n-t$, and exactly $nt=O \left( \frac{n\log n}{\kappa} \left(\frac{\log m}{\eta}\right)^d \right)$ elements remain unassigned.
\end{theorem}

\begin{proof}
Since, for each $\ell \in [d]$, the function $f_\ell$ is $\lambda$-Lipschitz and $f_\ell(\varnothing)=0$, we have $|f_\ell(S)|\leq m\lambda$ for every subset $S\subseteq E$. We partition the range \([-m\lambda,m\lambda]\) into the interval \([-\lambda/2,\lambda/2]\) and, for each \(a=1,\ldots,\lceil\log_{1+\eta}(2m)\rceil\), the intervals 
\[\left((1+\eta)^{a-1}\frac{\lambda}{2}, \,(1+\eta)^a \frac{\lambda}{2} \right] \qquad \text{and} \quad \left[-(1+\eta)^a\frac{\lambda}{2}, \,-(1+\eta)^{a-1} \frac{\lambda}{2} \right). \]
Note that, since \(m\geq 2\) and \(0<\eta\leq 1\), the number of intervals is at most \(1+2 \left\lceil \log_{1+\eta}(2m) \right\rceil \leq 4 \log_{1+\eta} m+3 \leq 7\log_{1+\eta}m.\)

For each $\ell\in[d]$, assign to every set $S\in\mathcal F_s$ a color $c_\ell(S)$ according to the interval containing $f_\ell(S)$. Thus, each coloring $c_\ell$ uses at most $q=\lceil7\log_{1+\eta}m\rceil$ colors.

Now color each set $S\in\mathcal F_s$ by the $d$-tuple $(c_1(S),\ldots,c_d(S))$. There are at most $q^d$ such tuples. Moreover, if two sets $S,S'$ receive the same tuple, then for every $\ell\in[d]$ their values $f_\ell(S)$ and $f_\ell(S')$ belong to the same interval. Values in the interval \([-\lambda/2,\lambda/2]\) differ by at most $\lambda$. Values in any positive interval are positive and within a factor of $(1+\eta)$ of each other, while values in any negative interval are negative and their magnitudes are within a factor of $(1+\eta)$ of each other.

By the choice of $s$, we have $m-ns=nt$. Thus, Theorem~\ref{thm:restricted-afl} and the choice of $t$ give
\begin{align*}
\chi\bigl(\mathrm{KG}^n(\mathcal F_s)\bigr)
\geq\frac{\kappa}{7\log n}\left\lceil\frac{nt+n}{n-1}\right\rceil
>\frac{\kappa t}{7\log n}
\geq q^d.
\end{align*}

Hence, the $d$-tuple coloring $(c_1(\cdot),\ldots,c_d(\cdot))$ has a monochromatic hyperedge consisting of $n$ pairwise disjoint sets $A_1,\ldots,A_n\in\mathcal F_s$, each of size $s$. By the construction of the colorings, monochromaticity ensures that, for each $\ell\in[d]$, all the values $f_\ell(A_i)$ belong to the same interval and hence satisfy one of the three stated guarantees, establishing the stated approximate equitability.

Finally, exactly $m-ns=nt$ elements remain unassigned.
\end{proof}

\section{Equitable Partitions with Matroid-Rank Guarantees} 
\label{section:matroid}

This section establishes the existence of approximately equitable partitions with rank guarantees for $n$-block matroids, i.e., matroids $M=(E,\mathcal I)$ whose ground set $E$ can be partitioned into $n$ disjoint bases. Let $m=|E|$ and let $r$ denote the rank of $M$, so $m=nr$. For $S\subseteq E$, write $r_M(S)$ for its rank.

We prove that the family of high-rank subsets is a large set family and invoke Theorem~\ref{thm:large-family-main} to obtain approximately equitable partial divisions $(A_1, \ldots, A_n)$. We then extend these to complete equi-partitions $(E_1, \ldots, E_n)$ in which every part has rank at least $r/2$ (\Cref{thm:matroid-main}).

\subsection{Expected Rank and Concentration in Block Matroids}

\begin{lemma}[Expected rank of a random subset]\label{lem:expected-rank}
Let \(M=(E,\mathcal I)\) be an \(n\)-block matroid of rank $r$, and let \(1\leq s\leq |E|\). For a uniformly random size-\(s\) subset $S$ of $E$, we have 
\[\mathbb E[r_M(S)] \geq r\left(1-\left(1-\frac1r\right)^s\right) \geq r\left(1-e^{-s/r}\right). \]
\end{lemma}

\begin{proof}
Draw elements \(e_1,\ldots,e_s\) independently and uniformly from \(E\), with replacement, and let \(R=\{e_1,\ldots,e_s\}\). For \(j=0,\ldots,s\), let random variable \(\gamma_j\) denote the rank after the first \(j\) draws, i.e., \(\gamma_j=r_M(\{e_1,\ldots,e_j\})\). Also, set \(\gamma_0=0\).

Fix an integer $a\in\{0,\ldots,r\}$ and condition on $\gamma_j=a$. By the augmentation axiom of matroids, each of the $n$ disjoint bases of $M$ contains at least $r-a$ elements whose addition to $\{e_1,\ldots,e_j\}$ increases its rank. Since the bases are disjoint and $e_{j+1}$ is drawn uniformly from $E$, the conditional probability $p$ that the rank increases satisfies
\[
p= \Pr\left\{\gamma_{j+1}=a+1\mid\gamma_j=a \right\} \geq \frac{n(r-a)}{m}=\frac{r-a}{r},
\]
where the last equality uses $m=nr$. Consequently,
\begin{align*}
\mathbb E[r-\gamma_{j+1}\mid\gamma_j=a]
&=p(r-a-1)+(1-p)(r-a)\\
&=(r-a)-p\\
&\leq (r-a)-\frac{r-a}{r}\\
&=\left(1-\frac1r\right)(r-a).
\end{align*}
Taking expectations and iterating from \(\gamma_0=0\), we obtain $\mathbb E[r-r_M(R)] \leq r\left(1-\frac1r\right)^s$. Therefore 
\begin{align}
\mathbb E[r_M(R)]
&\geq r\left(1-\left(1-\frac1r\right)^s\right) \geq r\left(1-e^{-s/r}\right).
\label{ineq:with-replace2}
\end{align}

Finally, extend \(R\) to an \(s\)-element subset \(S\) by adding uniformly random elements from \(E\setminus R\). By symmetry, \(S\) is uniformly distributed over all \(s\)-element subsets of \(E\). Since \(R\subseteq S\) and the rank function \(r_M\) is monotone, we have \(\mathbb E[r_M(S)]\geq\mathbb E[r_M(R)].\)
This bound and \Cref{ineq:with-replace2} establish the lemma.
\end{proof}

\begin{lemma}[Rank concentration]\label{lem:rank-tail}
Let \(M=(E,\mathcal I)\) be an \(n\)-block matroid of rank \(r\), and let \(S\) be a uniformly random size-\(s\) subset of \(E\), where \(9r/10\leq s\leq r\). Then 
\[\Pr\bigl\{r_M(S)<r/2\bigr\}\leq e^{-r/300}. \]
\end{lemma}

\begin{proof}
As in the proof of Lemma~\ref{lem:expected-rank}, let $R$ be the set of elements obtained via $s$ independent uniform draws $e_1,\ldots,e_s$ from $E$. Write $Z=r_M(R)$ and $\mu=\mathbb E[Z]$. 

The matroid rank function $r_M$ is nonnegative, monotone, and submodular, with marginal values in $\{0,1\}$. Hence it is self-bounding~\cite[Lemma~2.4]{vondrak2010note}. The same self-bounding property holds for $Z$ as a function of the independent draws $e_1,\ldots,e_s$. The concentration inequality for self-bounding functions~\cite[Section~6.7]{BoucheronLugosiMassart2013}
therefore gives, for $0\leq a\leq\mu$, 
\begin{equation}\label{ineq:conc-ineq}
\Pr\{Z\leq a\} \leq \exp\left(-\frac{(\mu-a)^2}{2\mu}\right) 
\end{equation}

By the argument in Lemma~\ref{lem:expected-rank}, $\mu\geq(1-e^{-s/r})r \geq(1-e^{-9/10})r.$  Setting $a=r/2$, we obtain
\[\frac{(\mu-r/2)^2}{2\mu} \geq  \frac{(1-e^{-9/10}-1/2)^2} {2(1-e^{-9/10})} \ r >\frac r{300}.\]
Here, the first inequality uses the fact that $(\mu-a)^2/\mu$ is increasing for $\mu\geq a$.
Therefore, \(\Pr\{Z<r/2\}\leq e^{-r/300}.\)

Finally, as in the proof of Lemma~\ref{lem:expected-rank}, extend $R$ to a uniformly random size-$s$ subset $S$ with $R\subseteq S$. The monotonicity of $r_M$ ensures that $r_M(S)\geq Z$, and hence the stated probability bound holds for $r_M(S)$. This completes the proof. 
\end{proof}

\subsection{Large Families of High-Rank Subsets}

For an integer $s$ with $9r/10\leq s\leq r$, define the family of high-rank subsets
\[\mathcal F_{\mathrm{rank}} \coloneqq \left\{S\in\binom{E}{s}:r_M(S)\geq r/2\right\}. \]
By Lemma~\ref{lem:rank-tail} and the fact that $s\leq r$, we have 
\[ |\mathcal F_{\mathrm{rank}}| \geq(1-e^{-r/300})\binom{m}{s} \geq(1-e^{-s/300})\binom{m}{s}. \]
Thus, $\mathcal F_{\mathrm{rank}}$ is a large set family with parameter $\kappa=1/300$.

\subsection{Equitable Partitions with Rank Guarantees}

This section shows that the ground set $E$ of any $n$-block matroid admits an approximately equitable (complete) equi-partition $(E_1,\ldots,E_n)$ in which the rank of each part $E_i$ is at least half the rank of the matroid. The result follows by applying Theorem~\ref{thm:large-family-main} to the large set family $\mathcal F_{\mathrm{rank}}$ and completing the resulting partial division.

\begin{theorem}\label{thm:matroid-main}
Let $M=(E,\mathcal I)$ be an $n$-block matroid of rank $r$, with $m=nr$ elements and $n\geq2$. Let $0<\eta\leq1$, and let $f:2^E\to\mathbb R$ be a $\lambda$-Lipschitz set function satisfying $f(\varnothing)=0$. Then, there exists an equi-partition $(E_1,\ldots,E_n)$ of $E$ such that $r_M(E_i)\geq r/2$ for every $i\in[n]$ and 
\[|f(E_i)-f(E_j)| \leq \eta |f(E_j)| + c_1 \lambda \frac{\log n\log m}{\eta} \qquad \text{for all } i,j\in[n], \]
where $c_1>0$ is an absolute constant.
\end{theorem}

\begin{proof}
Set $t=\lceil 300K \log n\cdot\log_{1+\eta}m\rceil$, where $K $ is an absolute constant, as required by Theorem~\ref{thm:large-family-main}. We consider two cases.

\noindent
\emph{Case ({\rm I}): $t\leq r/10$.} Set $s=r-t=m/n-t$ and note that $m,n,s,t$ satisfy \eqref{eq:parameter-regime}. Since $9r/10\leq s\leq r$, the family $\mathcal F_{\mathrm{rank}}$ is a large set family with parameter $\kappa=1/300$. Hence, by Theorem~\ref{thm:large-family-main}, there exist pairwise disjoint sets $A_1,\ldots, A_n \in\mathcal F_{\mathrm{rank}}$, each of size $s$. In each of the three cases of Theorem~\ref{thm:large-family-main}, we have \(|f(A_i)-f(A_j)| \leq \eta |f(A_j)| + \lambda\) for all $i, j \in [n]$. 

Further, Theorem~\ref{thm:large-family-main} ensures that exactly $nt$ elements are not assigned among the sets $A_i$. Add exactly $t$ of these elements to each $A_i$ to obtain an equi-partition 
$(E_1,\ldots,E_n)$ of $E$. Since rank function $r_M$ is monotone and $A_i \in \mathcal F_{\mathrm{rank}}$, we have $r_M(E_i) \geq r_M(A_i)\geq r/2$ for every $i\in[n]$.

Moreover, by Lipschitzness, $|f(E_i)-f(A_i)| \leq \lambda t$ for every  $i\in[n]$. Consequently, for all $i,j\in[n]$,
\begin{align*}
|f(E_i)-f(E_j)|
&\leq |f(A_i)-f(A_j)|+2\lambda t\\
&\leq \eta|f(A_j)|+\lambda+2\lambda t\\
&\leq \eta|f(E_j)|+\eta\lambda t+\lambda+2\lambda t\\
&\leq \eta|f(E_j)|+4\lambda t \tag{since $\eta\leq1$ and $t\geq1$}
\end{align*}

\noindent
\emph{Case ({\rm II}): $t>r/10$.}
Since $M$ is an $n$-block matroid, its ground set admits a partition $(E_1,\ldots,E_n)$ into $n$ bases. In particular, $|E_i|=r_M(E_i)=r \leq 10 t$ for every $i\in[n]$. Since $f(\varnothing)=0$ and $f$ is $\lambda$-Lipschitz, we have 
\[|f(E_i)-f(E_j)| \leq |f(E_i)|+|f(E_j)| \leq 2\lambda r\leq 20\lambda t \qquad\text{for all }i,j\in[n]. \]

Thus, in both cases, we obtain an equi-partition satisfying the desired rank guarantee and $|f(E_i)-f(E_j)|\leq\eta|f(E_j)|+20\lambda t$ for all $i,j\in[n]$. The choice of $t=\lceil 300K \log n\cdot\log_{1+\eta}m\rceil$ ensures that the additive term in the approximate equitability guarantee  is at most $c_1 \lambda\log n\log m/\eta$, for an absolute constant $c_1$. This completes the proof.
\end{proof}

\section{Equitable Partitions under Bounded VC Dimension}
\label{section:clustering}

This section shows how our approximate equitability results can be applied to range spaces of bounded VC dimension. A range space \((E,\mathcal R)\) consists of a ground set \(E\) of \(m\) elements and a collection \(\mathcal R\subseteq 2^E\) of subsets of \(E\), called ranges. We consider range spaces of bounded VC dimension \(d\)~\cite{Matousek2002}. In geometric contexts, for instance, \(E\) may be a set of points in the plane, while \(\mathcal R\) consists of the subsets of \(E\) induced by disks, axis-parallel rectangles, or halfplanes. 

For $0<\varepsilon\leq 1$, a subset $S\subseteq E$ is said to be an $\varepsilon$-approximation of $(E,\mathcal R)$ if
\[\left|\frac{|S\cap R|}{|S|}-\frac{|R|}{m}\right|\leq \varepsilon \qquad\text{for every } R\in\mathcal R. \]
That is, an \(\varepsilon\)-approximation \(S\) provides a representative subset of \(E\) that approximately preserves the relative sizes of all ranges. In particular, for every range \(R\in\mathcal R\), if \(|R|=\alpha |E|\), then \(|S\cap R|\approx \alpha |S|\). Such approximations have numerous applications, including clustering (coresets), geometric discrepancy, and range counting~\cite{MustafaVaradarajan2017}.

For an integer $s\geq1$, consider the set family \[ \mathcal F_{\mathrm{rep}}\coloneqq \left\{S\in\binom{E}{s}: S\text{ is an }\varepsilon\text{-approximation of }(E,\mathcal R) \right\}. \]

Standard VC-dimension bounds (see, e.g.,~\cite[Theorem 12.2.4]{HarPeled2011}) imply that a uniformly random size-$s$ subset $S$ of $E$ satisfies
\[\Pr\{S\notin\mathcal F_{\mathrm{rep}}\} \leq \left(\frac{d}{\varepsilon}\right)^d \exp(-c\varepsilon^2s),\]
for an absolute constant $c>0$. For fixed $d$ and $\varepsilon$, and sufficiently large $s$, we have \( \left(\frac{d}{\varepsilon}\right)^d \leq \exp\left(\frac{c\varepsilon^2s}{2}\right), \)
and hence \(\Pr\{S\notin\mathcal F_{\mathrm{rep}}\} \leq e^{-\kappa s},\) where $\kappa=c\varepsilon^2/2$ (taking $c\leq 1$ without loss of generality). Hence, \(|\mathcal F_{\mathrm{rep}}| \geq (1-e^{-\kappa s})\binom{m}{s}\), and we get that $\mathcal F_{\mathrm{rep}}$ is a large set family with parameter $\kappa=c\varepsilon^2/2$. We now use this observation to establish the following result on equitable partitions under bounded VC dimension.

\begin{theorem}\label{thm:representative-main}
Let $(E,\mathcal R)$ be a range space of VC dimension $d$, with $|E|=m$, and let $0<\eta,\varepsilon\leq1$. Let $f:2^E\to\mathbb R$ be a $\lambda$-Lipschitz set function satisfying $f(\varnothing)=0$. Let $m,n,s,t$ satisfy \eqref{eq:parameter-regime}, with $t=\lceil c_1 \varepsilon^{-2}\log n\cdot\log_{1+\eta}m\rceil$, for a sufficiently large absolute constant $c_1$. Also, let $s$ be sufficiently large in terms of $d$ and $\varepsilon$.

Then, there exist pairwise disjoint size-$s$ sets $A_1,\ldots,A_n\subseteq E$ such that each $A_i$ is an $\varepsilon$-approximation of $(E,\mathcal R)$ and 
\[|f(A_i)-f(A_j)|\leq\eta|f(A_j)|+\lambda \qquad\text{for all }i,j\in[n]. \]

Exactly $nt=O \left( \frac{n\log n\log m}{\varepsilon^2\eta} \right)$ elements remain unassigned.
\end{theorem}

\begin{proof}
By the preceding concentration bound, $\mathcal F_{\mathrm{rep}}$ is a large set family with parameter $\kappa=c\varepsilon^2/2$. Hence, by Theorem~\ref{thm:large-family-main}, with the stated choice of $t$ (absorbing the absolute factor $2/c$ into $c_1$), there exist pairwise disjoint sets $A_1,\ldots,A_n\in\mathcal F_{\mathrm{rep}}$ satisfying the stated approximate equitability guarantee. 

By definition of $\mathcal F_{\mathrm{rep}}$, each $A_i$ is  of size $s$ and is an $\varepsilon$-approximation of $(E,\mathcal R)$. Finally, exactly $m-ns=nt=O(n\log n\log m/(\varepsilon^2\eta))$ elements 
remain unassigned. The theorem stands proved. 
\end{proof}

We next show that the partial division in Theorem~\ref{thm:representative-main} can be extended to an equi-partition while retaining approximate representation requirement and approximate equitability.

\begin{theorem}\label{thm:representative-complete}
Let $(E,\mathcal R)$ be a range space of VC dimension $d$, with $|E|=m$, and let $0<\eta,\varepsilon\leq1$. Let $f:2^E\to\mathbb R$ be a $\lambda$-Lipschitz set function satisfying $f(\varnothing)=0$. Set $t=\lceil 4c_1\varepsilon^{-2}\log n\cdot\log_{1+\eta}m\rceil$, where $c_1$ is a sufficiently large absolute constant. Assume that $m,n,s,t$ satisfy \eqref{eq:parameter-regime}, that $s$ is sufficiently large in terms of $d$ and $\varepsilon$, and that $t \leq \varepsilon m/(2n)$.
Then, there exists an equi-partition $(E_1,\ldots,E_n)$ of $E$ such that each $E_i$ is an $\varepsilon$-approximation of $(E,\mathcal R)$ and
\[|f(E_i)-f(E_j)|\leq\eta|f(E_j)|+O\left(\frac{\lambda\log n\log m}{\varepsilon^2\eta}\right) \qquad\text{for all }i,j\in[n]. \]
\end{theorem}

\begin{proof}
Apply Theorem~\ref{thm:representative-main} with accuracy parameter $\varepsilon/2$ to obtain pairwise disjoint size-$s$ sets $A_1,\ldots,A_n$. Distribute the remaining $nt$ elements equally among these sets to obtain an equi-partition $(E_1,\ldots,E_n)$ of $E$. In particular, $A_i\subseteq E_i$ and $|E_i\setminus A_i|=t$ for every $i\in[n]$.

For every $i\in[n]$ and $R\in\mathcal R$, we have
\begin{align*}
\left|\frac{|E_i\cap R|}{m/n}-\frac{|R|}{m}\right|
&=\frac{n}{m}\left||E_i\cap R|-(s+t)\frac{|R|}{m}\right|\\
&\leq\frac{n}{m}\left(\left||A_i\cap R|-s\frac{|R|}{m}\right|+t\right) \tag{triangle inequality} \\
&\leq\frac{n}{m}\left(s\frac{\varepsilon}{2}+t\right) \tag{$A_i$  is an $(\varepsilon/2)$-approximation} \\
&\leq\frac{\varepsilon}{2}+\frac{nt}{m} \tag{$s\leq m/n$} \\ 
& \leq\varepsilon \tag{$nt/m\leq\varepsilon/2$}
\end{align*} 
Thus, each $E_i$ is an $\varepsilon$-approximation of $(E,\mathcal R)$.

By Lipschitzness, $|f(E_i)-f(A_i)|\leq\lambda t$ for every $i\in[n]$. Consequently, for all $i,j\in[n]$,
\begin{align*}
|f(E_i)-f(E_j)|
&\leq |f(A_i)-f(A_j)|+2\lambda t\\
&\leq \eta|f(A_j)|+\lambda+2\lambda t\\
&\leq \eta|f(E_j)|+4\lambda t,
\end{align*}
where the last inequality follows from $\eta\leq1$ and $t\geq1$. The stated approximate equitability follows from the choice of $t$.
\end{proof}

This result has a natural interpretation in the context of fair clustering, as described below.

\subsection{Fair Clustering with Equitable Costs}
Given a set $E$ of data points and a family $\mathcal R$ of subsets of $E$ representing potentially overlapping demographic groups, a central requirement in fair clustering is to find clusters that reflect the demographic composition of $E$~\cite{ChierichettiEtAl2017,BeraEtAl2019}.

The range space $(E,\mathcal R)$ provides a natural framework for capturing these demographic groups, and  $\varepsilon$-approximations capture the above representation requirement. Specifically, with $m=|E|$, here we seek an equi-partition $E_1,\ldots,E_n$ of $E$ such that, for every group (subset) $R\in\mathcal R$ with $|R|=\alpha m$, each cluster $E_i$ contains approximately $\alpha|E_i|$ members of $R$. That is, we seek clusters $E_1,\ldots,E_n$ satisfying
\[\left|\frac{|E_i\cap R|}{m/n}-\frac{|R|}{m}\right| \leq\varepsilon \qquad \text{for all } i\in[n]\text{ and }R\in\mathcal R. \]
Such a representation requirement is captured, in particular, by the fair-clustering framework of~\cite{BeraEtAl2019}, by setting appropriate upper and lower bounds on the fraction of each demographic group within every cluster.

When the range space $(E,\mathcal R)$ has bounded VC dimension\footnote{For instance, if $E$ is a set of points in $\mathbb R^k$ and $\mathcal R$ consists of the subsets  induced by axis-parallel hyperrectangles, then the VC dimension of $(E,\mathcal R)$ is at most $2k$.}, Theorem~\ref{thm:representative-complete} guarantees the existence of an equi-partition $E_1,\ldots,E_n$ of $E$ that satisfies the above representation requirement and is approximately equitable with respect to a Lipschitz set function $f$. The function $f$ can, for instance, capture 
the contribution of an individual cluster to standard clustering objectives, such as $k$-means and $k$-median.

Note that, while prior work on fair clustering seeks to minimize the overall clustering cost subject to the representation requirement, our objective is to ensure that the individual clusters have similar costs while satisfying the same requirement.

\section{Equitable Partitions under Independence Constraints}
\label{section:coloring}

This section considers partitions of the vertices of a graph into independent subsets. In particular, we establish the existence of disjoint vertex subsets $E_1, \ldots, E_n$ that are approximately equitable and nearly independent, in the sense that deleting at most an $\varepsilon$ fraction of the vertices from each subset $E_i$ makes it independent.

\begin{theorem}\label{thm:independence-main}
Let $G$ be a graph on $m\geq2$ vertices with maximum degree $\Delta$, and let $0<\eta,\varepsilon\leq1$. Let $n\geq2$ be an integer satisfying $n \geq 8\Delta/\varepsilon$. Also, let $f:2^E\to\mathbb R$ be a $\lambda$-Lipschitz set function with $f(\varnothing)=0$. Then, there exist pairwise disjoint, equal-size vertex sets $A_1,\ldots,A_n$ such that each $A_i$ contains an independent subset of size at least $(1-\varepsilon)|A_i|$ and
\[
|f(A_i)-f(A_j)|\leq\eta|f(A_j)|+\lambda \qquad\text{for all }i,j\in[n].
\]
Furthermore, at most $O\left(\frac{n\log n\log m}{\varepsilon\eta}\right)$ vertices remain unassigned.
\end{theorem}

\begin{proof}
Set $t=\lceil (2K/\varepsilon)\log n\cdot\log_{1+\eta}m\rceil$, where $K$ is the absolute constant in Theorem~\ref{thm:large-family-main}. 

Note that, if $t>m/(10n)$, then setting $A_i=\varnothing$ for all $i \in [n]$ gives the desired guarantees, with all the $m<10nt=O(n\log n\log m/(\varepsilon\eta))$ vertices remain unassigned.

For the remainder of the proof we assume that $t\leq m/(10n)$ and set $s=m/n-t$. Let $E$ denote the vertex set of $G$ and consider the family
\[ \mathcal F_{\mathrm{ind}} \coloneqq \left\{ S \in \binom{E}{s} : S \text{ contains an independent subset of size at least } (1-\varepsilon)s\right\}. \]

We next show that $\mathcal F_{\mathrm{ind}}$ is a large set family with parameter $\kappa=\varepsilon/2$.

We generate a uniformly random size-$s$ subset $S$ of $E$ by sampling vertices $v_1,\ldots,v_s$ sequentially without replacement. Throughout the sampling process, we maintain an independent set 
$I$, initially empty. At iteration $i$, we add $v_i$ to $I$ if it has no neighbor in $I$, and discard it otherwise. Let $D_i$ denote the event that $v_i$ is discarded. By construction, $I\subseteq S$ is independent and $|I|=s-\sum_{i=1}^s \mathbf{1}\{D_i\}$.

Conditioned on any realization of the first $i-1$ sampled vertices, at most $(i-1)\Delta$ of the remaining vertices have a neighbor in $I$. Hence,
\[ \Pr \{D_i\mid v_1,\ldots,v_{i-1}\} \leq \frac{(i-1)\Delta}{m-i+1} \leq \frac{s\Delta}{m-s} \leq \frac{\varepsilon}{7}, \]
where the last inequality follows from $s \leq m/n \leq \varepsilon m/(8\Delta) \leq m/8$; recall that $n \geq 8\Delta/\varepsilon$.  

Set $k=\lceil\varepsilon s\rceil$. For any fixed choice of  $k$ iterations $i_1<\cdots<i_k$, the chain rule of conditional probability gives
\[\Pr \left\{\bigcap_{j=1}^k D_{i_j}\right\} =\prod_{j=1}^k \Pr\left\{D_{i_j}\mid\bigcap_{\ell<j}D_{i_\ell}\right\} \leq \left(\frac{\varepsilon}{7}\right)^k. \]
Here, each conditional probability is at most $\varepsilon/7$, since this bound holds for every realization of the vertices sampled before iteration $i_j$.

Moreover, note that if $S\notin\mathcal F_{\mathrm{ind}}$, then at least $k$ vertices must have been discarded during the $s$ iterations. Hence, by a union bound over all choices of $k$ iterations, we obtain
\begin{align*}
\Pr\{S\notin\mathcal F_{\mathrm{ind}}\} &\leq \sum_{1\leq i_1<\cdots<i_k\leq s} \Pr\left\{\bigcap_{j=1}^k D_{i_j}\right\} \leq \binom{s}{k}\left(\frac{\varepsilon}{7}\right)^k \leq \left(\frac{es\varepsilon}{7k}\right)^k \leq \left(\frac{e}{7}\right)^k \leq e^{-\varepsilon s/2},
\end{align*}
where the last two inequalities follow from $k\geq\varepsilon s$ and $e/7\leq e^{-1/2}$. Consequently, $|\mathcal F_{\mathrm{ind}}|\geq (1-e^{-\varepsilon s/2})\binom{m}{s}$, as stated.

Applying Theorem~\ref{thm:large-family-main} with $\kappa=\varepsilon/2$ and the stated choice of $t$, we obtain pairwise disjoint sets $A_1,\ldots,A_n\in\mathcal F_{\mathrm{ind}}$ satisfying the desired approximate equitability guarantee. By definition of $\mathcal F_{\mathrm{ind}}$, each $A_i$ has size $s$ and contains an independent subset of size at least $(1-\varepsilon)s$. Finally, the number of unassigned vertices is $m-ns=nt=O(n\log n\log m/(\varepsilon\eta))$.
\end{proof}

We next show that the partial division obtained in Theorem~\ref{thm:independence-main} can be extended to a partition of the entire vertex set while preserving the near-independence guarantee. The key observation is that, since the maximum degree $\Delta$ is small relative to $n$, each unassigned vertex can be added to many of the allocated subsets without introducing an edge. By choosing a smallest such subset at each step, we control both the sizes of the resulting subsets and the additive term in approximate equitability.

\begin{theorem}\label{thm:independence-complete}
Let $G$ be a graph on $m$ vertices with maximum degree $\Delta$, and let $0<\eta,\varepsilon\leq1$. Let $n$ be an integer that satisfies $n\geq8\Delta/\varepsilon$. Also, let $f:2^E\to\mathbb R$ be a $\lambda$-Lipschitz set function satisfying $f(\varnothing)=0$. Then, there exists a (complete) partition $(E_1,\ldots,E_n)$ of the vertex set of $G$ such that each $E_i$ contains an independent subset of size at least $(1-\varepsilon)|E_i|$. Furthermore, for all $i,j\in[n]$,
\begin{align*}
|f(E_i)-f(E_j)|&\leq \eta|f(E_j)|+O\left(\frac{\lambda\log n\log m}{\varepsilon\eta}\right).
\end{align*}
\end{theorem}

\begin{proof}
Let $A_1,\ldots,A_n$ be the equal-size, pairwise disjoint sets obtained in Theorem~\ref{thm:independence-main}, and let $u =m-\sum_{i=1}^n|A_i|$ denote the number of unassigned vertices. Recall that $u=O(n\log n\log m/(\varepsilon\eta))$. 

We allocate the unassigned vertices one at a time to obtain a partition $(E_1,\ldots,E_n)$ of the vertex set. Specifically, initialize $E_i=A_i$ for every $i\in[n]$ and assign each unassigned vertex $v$ to a smallest set $E_i$ that contains no neighbor of $v$. Since $v$ has at most $\Delta$ neighbors, at least $n-\Delta\geq 7n/8$ sets are eligible at each step. Thus, the procedure assigns every vertex and yields a complete partition.

Before each assignment, fewer than $u$ vertices have been added to the sets. Since the sets $A_i$ are of equal size, the chosen set contains fewer than $u/(n-\Delta)$ newly assigned vertices. Hence, at the end of the procedure, we have $|E_i\setminus A_i|\leq T$ for every $i\in[n]$, where
\[T \coloneqq \left\lceil\frac{q}{n-\Delta}\right\rceil =O\left(\frac{\log n\log m}{\varepsilon\eta}\right). \]
%In particular, $\bigl||E_i|-|E_j|\bigr|\leq L$ for all $i,j\in[n]$.

Furthermore, for each $i\in[n]$, let $I_i\subseteq A_i$ be an independent set of size at least $(1-\varepsilon)|A_i|$. By the assignment rule, $I_i\cup(E_i\setminus A_i)$ is independent 
and has size at least $(1-\varepsilon)|A_i|+|E_i\setminus A_i| \geq(1-\varepsilon)|E_i|$.

Finally, since $f$ is $\lambda$-Lipschitz and $|E_i\setminus A_i|\leq T$, we have $|f(E_i)-f(A_i)|\leq\lambda T$ for every $i\in[n]$. Combining this bound with the approximate equitability guarantee 
of the sets $A_i$, we obtain, for all $i,j\in[n]$,
\begin{align*}
|f(E_i)-f(E_j)|
&\leq |f(A_i)-f(A_j)|+2\lambda T\\
&\leq \eta|f(A_j)|+\lambda+2\lambda T\\
&\leq \eta|f(E_j)|+ \eta \lambda L + \lambda+2\lambda T\\
&\leq \eta|f(E_j)|+\lambda(1+3T).
\end{align*}
The stated guarantee follows from the bound on $T$. This completes the proof. 
\end{proof}

\section{Equitable Partitions under Knapsack Constraints}
\label{section:knapsack}

As another application of our chromatic bounds for Kneser hypergraphs on large set families, we consider partitions under knapsack constraints. Here, each element $e\in E$ has a nonnegative weight $w(e)$, and we write $w(S)=\sum_{e \in S} w(e)$ for every subset $S\subseteq E$. The objective is to obtain an approximately equitable partition $(E_1, \ldots, E_n)$ in which the weight of each part $E_i$ is close to its proportional share, $w(E)/n$. We show that if no individual element has a disproportionately high weight relative to the average weight, $w(E)/m$, then such a partition exists (\Cref{thm:knapsack-complete}).  

\begin{theorem}\label{thm:knapsack-main}
Let $E$ be a ground set of $m$ elements with nonnegative weights $w:E\to\mathbb R_{\geq0}$, and let $n\geq2$. 
Suppose that, for a parameter $\beta\geq1$,
\[w(e)\leq\beta\frac{w(E)}{m} \qquad\text{for every }e\in E. \]
Let $f:2^E\to\mathbb R$ be a $\lambda$-Lipschitz set function satisfying $f(\varnothing)=0$, and let $0< \eta, \varepsilon \leq1$. Then, there exist pairwise disjoint, equal-size sets $A_1,\ldots,A_n\subseteq E$ such that, for all $i,j\in[n]$, 
\[w(A_i)\leq(1+\varepsilon)\frac{w(E)}{n} \qquad\text{and} \qquad |f(A_i)-f(A_j)|\leq\eta|f(A_j)|+\lambda. \]
Furthermore, at most $O\left(\frac{\beta n\log n\log m}{\varepsilon^2\eta}\right)$ elements remain unassigned.
\end{theorem}

\begin{proof}
Set $t=\left\lceil c_2 \frac{\beta}{\varepsilon^2} \log n\cdot\log_{1+\eta}m\right\rceil$, where $c_2$ is a sufficiently large absolute constant. We consider two cases.

\noindent
\emph{Case ({\rm I}): $t\leq m/(10n)$.} Set $s=m/n-t$ and define the family 
\[\mathcal F_{\mathrm{knap}} \coloneqq \left\{S\in\binom{E}{s}: w(S)\leq(1+\varepsilon)\frac{w(E)}{n}\right\}. \]
Let $S$ be a uniformly random size-$s$ subset of $E$. Note that $\mathbb E[w(S)] = sw(E)/m \leq w(E)/n$, where the last inequality follows from $s \leq m/n$. Since the weight of each element is at most $\beta w(E)/m$, the Chernoff bound for sampling without replacement \cite{DubhashiPanconesi2009} gives
\[
\Pr\left\{w(S)>(1+\varepsilon)\frac{w(E)}{n}\right\}
\leq \exp\left(-\frac{\varepsilon^2m}{3\beta n}\right)
\leq \exp\left(-\frac{\varepsilon^2s}{3\beta}\right).
\]
Hence,
\[|\mathcal F_{\mathrm{knap}}| \geq\left(1-e^{-\varepsilon^2s/(3\beta)}\right)\binom{m}{s}. \]

Thus, $\mathcal F_{\mathrm{knap}}$ is a large set family with parameter $\kappa=\varepsilon^2/(3\beta)$. By Theorem~\ref{thm:large-family-main}, with the stated choice of $t$, there exist pairwise disjoint sets $A_1,\ldots,A_n\in\mathcal F_{\mathrm{knap}}$ satisfying the desired approximate equitability guarantee. By definition, each set has size $s$ and satisfies the desired weight bound. Exactly $m-ns=nt$ elements remain unassigned.

\medskip

\noindent
\emph{Case ({\rm II}): $t>m/(10n)$.} Set $A_i=\varnothing$ for every $i\in[n]$. Since $f(\varnothing)=0$ and $w(\varnothing)=0$, the desired weight and approximate equitability guarantees hold trivially.
In this case, all $m<10nt$ elements remain unassigned.  

Thus, in both cases, we obtain an equal-size partial allocation satisfying the desired weight and approximate equitability guarantees, with at most $10nt$ elements unassigned. The choice of $t=\left\lceil c_2 \frac{\beta}{\varepsilon^2} \log n\cdot\log_{1+\eta}m\right\rceil$ ensures that the number of unassigned elements is $O \left( \frac{ n \beta \log n\log m}{ \varepsilon^2\eta} \right)$. This completes the proof of the theorem. 
\end{proof}

%
%\paragraph{Remark.} In \Cref{thm:knapsack-main} the bound on the number of unassigned elements, together with the assumption $w(e)\leq\beta w(E)/m$, implies that the total unassigned weight is at most
%\[O\left(\frac{\beta^2 n\log n\log m} {m\varepsilon^2\eta}\right)w(E). \]
%Specifically, if $m/n \gtrsim \beta^2\log n\log m/ (\varepsilon^3\eta)$, then at least $(1-\varepsilon)w(E)$ of the total weight is assigned. 

We next show that, under an appropriate parameter regime, the partial allocation obtained in Theorem~\ref{thm:knapsack-main} can be extended to an equi-partition of the ground set while preserving the weight guarantee. 

\begin{theorem}\label{thm:knapsack-complete}
Let $E$ be a ground set of $m$ elements with nonnegative weights $w:E\to\mathbb R_{\geq0}$, and let $n\geq2$. Suppose that, for a parameter $\beta\geq1$, we have $w(e)\leq\beta\frac{w(E)}{m}$ for every $e \in E$. Let $f:2^E\to\mathbb R$ be a $\lambda$-Lipschitz set function satisfying $f(\varnothing)=0$, and let $0<\eta,\varepsilon\leq1$.
If, for a sufficiently large absolute constant $c_2 \geq 1$, 
\[\frac{m}{n} \geq \frac{c_2 \beta^2\log n\log m}{\varepsilon^3\eta}, \]
then there exists an equi-partition $(E_1,\ldots,E_n)$ of $E$ such that, for all $i,j\in[n]$,
\begin{align*}
w(E_i)&\leq(1+\varepsilon)\frac{w(E)}{n}, \qquad \text{ and }\\ 
|f(E_i)-f(E_j)|&\leq\eta|f(E_j)| + O\left(\frac{\lambda\beta\log n\log m}{\varepsilon^2\eta}\right).
\end{align*}
\end{theorem}

\begin{proof}
We invoke Theorem~\ref{thm:knapsack-main} with parameter $\varepsilon/2$ to obtain pairwise disjoint, equal-size sets $A_1,\ldots,A_n$ satisfying $w(A_i)\leq(1+\varepsilon/2)w(E)/n$ and $|f(A_i)-f(A_j)|\leq\eta|f(A_j)|+\lambda$, for all $i,j\in[n]$.

Write $t=m/n-|A_1|$ and note that $t=O(\beta\log n\log m/(\varepsilon^2\eta))$. Next, we distribute the $nt$ unassigned elements arbitrarily and evenly among the sets $A_1,\ldots,A_n$ to obtain an equi-partition $(E_1,\ldots,E_n)$ of $E$. Since each element has weight at most $\beta w(E)/m$ and $|E_i\setminus A_i|=t$, it holds that 
\[ w(E_i)\leq w(A_i)+t\beta\frac{w(E)}{m} \leq\left(1+\frac{\varepsilon}{2}\right)\frac{w(E)}{n} + t\beta\frac{w(E)}{m} \leq(1+\varepsilon)\frac{w(E)}{n}. \]
Here, the last inequality follows from the assumed parameter regime, which gives us $t\leq\varepsilon m/(2\beta n)$.

Finally, since $f$ is $\lambda$-Lipschitz, we have $|f(E_i)-f(A_i)|\leq\lambda t$ for every $i\in[n]$. Combining this bound with the approximate equitability guarantee of the sets $A_i$, we obtain, for all $i,j\in[n]$,
\begin{align*}
|f(E_i)-f(E_j)|
&\leq |f(A_i)-f(A_j)|+2\lambda t\\
&\leq\eta|f(A_j)|+\lambda+2\lambda t\\
&\leq\eta|f(E_j)|+\lambda(1+3t).
\end{align*}
Finally, the stated guarantee follows from the fact that $t=O(\beta\log n\log m/(\varepsilon^2\eta))$. The theorem stands proved. 
\end{proof}

\section{Towards the Necessity of the Large Set Family Assumption}

Complementing Theorem~\ref{thm:large-family-main}, we show that approximate equitability is not guaranteed even if the underlying set family contains a $(1-o(1))$ fraction of all size-$s$ subsets. Specifically, we construct a set family $\mathcal X \subseteq \binom{E}{s}$ of cardinality $|\mathcal X|\geq (1-o(1))\binom{m}{s}$ that contains $n$ pairwise disjoint sets, but no such collection of sets is approximately 
equitable. This holds even for additive set functions and with the same choice of the deficit parameter $t$ as in Theorem~\ref{thm:large-family-main}.

\begin{theorem}\label{thm:large-family-lower-bound}
Let $m,n,s,t$ satisfy~\eqref{eq:parameter-regime}, with $n$ even and $t=O(\log m\log n)$. Further, assume that $\log m\log n=o(\sqrt{m/n})$. Then, there exist a set family $\mathcal X\subseteq\binom{E}{s}$ of cardinality
\[|\mathcal X|\geq \left(1-O\left(\frac{\log m\log n}{\sqrt{m/n}}\right)\right) \binom{m}{s} \]
and a $1$-Lipschitz additive set function $f:2^E\to\mathbb R$ such that $\mathcal X$ contains $n$ pairwise disjoint sets. However, every collection of $n$ pairwise disjoint subsets $A'_1,\ldots,A'_n\in\mathcal X$ contains two subsets $A'_i$ and $A'_j$ with
\[f(A'_i)\geq \log m\log n \qquad\text{and} \qquad f(A'_j)\leq -\log m\log n. \]
In particular, no such collection of $n$ subsets satisfies any of the three approximate equitability guarantees in Theorem~\ref{thm:large-family-main}.
\end{theorem}

\begin{proof}
We partition the ground set $E$ into two equal-size subsets $P$ and $N$, and define the additive set function $f(S)=|S\cap P|-|S\cap N|$, for every $S\subseteq E$. Note that $f$ is $1$-Lipschitz and $f(E)=f(\varnothing)=0$.

Set integer $\widehat{t}=t+\lceil\log m\log n\rceil$. Furthermore, given that $t=O(\log m\log n)$ and $\log m \log n = o(\sqrt{m/n})$, we have 
$\widehat{t}=O(\log m\log n)$ and $\widehat{t}\leq s-1$ for sufficiently large $m$. Consider the set family
\[\mathcal X=\left\{S\in\binom{E}{s}: |f(S)|\geq\widehat{t}\right\}. \]

\paragraph{Cardinality of $\mathcal X$.}
Consider a uniformly random size-$s$ subset $S$ of $E$, and note that the random variable $Z=|S\cap P|$ follows a hypergeometric distribution. In particular,
\[\Pr\{Z=k\}=\frac{\binom{m/2}{k}\binom{m/2}{s-k}}{\binom{m}{s}}. \]

Recall that the mode of the hypergeometric distribution is attained at $k=s/2$.\footnote{For ease of exposition, we assume that $s$ is even. The case of odd $s$ follows analogously.} Hence, applying Stirling's approximation $a!=\Theta(\sqrt{a}(a/e)^a)$, we obtain 
\begin{align*}
\max_k\ \Pr\{Z=k\} &=\frac{\binom{m/2}{s/2}^2}{\binom{m}{s}} \\ 
&=\left(\frac{(m/2)!}{(s/2)!\,((m-s)/2)!}\right)^2 \frac{s!\,(m-s)!}{m!} \\
&=\Theta\left(\frac{m}{s(m-s)}\sqrt{\frac{s(m-s)}{m}} \cdot \frac{(m/2)^m}{(s/2)^s\,((m-s)/2)^{m-s}} \cdot \frac{s^s(m-s)^{m-s}}{m^m}\right) \\
&=\Theta\left(\sqrt{\frac{m}{s(m-s)}}\right) =O\left(\frac{1}{\sqrt{s}}\right),
\end{align*}
where the last bound follows from $s\leq m/2$.

Since $f(S)=2Z-s$, we have
\[\Pr\{S\notin\mathcal X\} =\Pr\{ |2Z-s|<\widehat{t} \} \leq \widehat{t}\ \max_k\ \Pr\{Z=k\} =O \left(\frac{\widehat{t}}{\sqrt{s}}\right). \]

Recall that $\widehat{t}=O(\log m\log n)$ and $s=\Theta(m/n)$. Therefore,
\[ |\mathcal X| =\left(1-\Pr\{S\notin\mathcal X\} \right) \binom{m}{s} \geq \left(1-O\left(\frac{\log m\log n}{\sqrt{m/n}}\right)\right) \binom{m}{s},
\]
as stated.

\paragraph{Existence of $n$ disjoint subsets in $\mathcal X$.}
Since $ns/2\leq m/2$, we can select $n/2$ pairwise disjoint size-$s$ subsets $A'_1,\ldots,A'_{n/2}$ of $P$ and another $n/2$ pairwise disjoint size-$s$ subsets $A'_{n/2+1},\ldots,A'_n$ of $N$. By construction, these $n$ sets are pairwise disjoint and satisfy $|f(A'_i)|=s>\widehat{t}$ for every $i\in[n]$. Hence, $A'_1,\ldots, A'_n \in\mathcal X$.

\paragraph{Absence of approximate equitability.}
Consider any collection of $n$ pairwise disjoint sets $A'_1,\ldots,A'_n\in\mathcal X$, and write $R=E\setminus\bigcup_{i=1}^n A'_i$ to denote the set of unassigned elements. We have 
\begin{align*}
\left|\sum_{i=1}^n f(A'_i)\right| & = \left| f(E) - f(R) \right| \tag{$f$ is additive} \\ 
& = |f(R)| \tag{$f(E) = 0$} \\
& \leq nt \tag{$|R| = nt$ and $f$ is $1$-Lipschitz}
\end{align*}

On the other hand, $|f(A'_i)|\geq\widehat{t}>t$ for every $i\in[n]$. Hence, the $n$ function values cannot all have the same sign. In particular, there exist indices $i,j\in[n]$ such that $f(A'_i)\geq\widehat{t} > \log m \log n$ and $f(A'_j)\leq-\widehat{t} < - \log m \log n$. Therefore, none of the three approximate equitability guarantees in Theorem~\ref{thm:large-family-main} is satisfied.  
This completes the proof. 
\end{proof}

%This underscores the role of the large set family assumption  in Theorem~\ref{thm:large-family-main}.

\subsection{Lower Bound for Complete Balanced Allocations}

The lower bound established in Theorem~\ref{thm:large-family-lower-bound} extends to complete balanced allocations. In particular, we show that approximate equitability cannot be achieved even by extending 
the sets from $\mathcal X$ to an equi-partition of $E$.

Consider any equi-partition $(E_1,\ldots,E_n)$ of $E$ such that each $E_i$ contains a set $A'_i\in\mathcal X$. Since $|E_i\setminus A'_i|=t$ and $f$ is $1$-Lipschitz, we have 
$|f(E_i)-f(A'_i)|\leq t$ for every $i\in[n]$. Recall from the proof of Theorem~\ref{thm:large-family-lower-bound} that there exist indices $i,j\in[n]$ such that $f(A'_i)\geq\widehat{t}$ 
and $f(A'_j)\leq-\widehat{t}$. Hence, 
\[f(E_i)\geq\widehat{t}-t\geq\log m\log n \qquad \text{and} \qquad f(E_j)\leq-\widehat{t}+t\leq-\log m\log n. \]
Here, the bounds follow from the choice of $\widehat{t}=t+\lceil\log m\log n\rceil$.

Therefore, even after extending the sets $A'_1,\ldots,A'_n$ to an equi-partition of $E$, the function values have opposite signs and an additive gap of at least $2\log m\log n$. Thus, approximate equitability cannot be achieved under any balanced completion of the partial allocation.

\section{Conclusion and Future Work}
This work shows that approximate equitability can always be achieved under sufficiently accommodating constraints. Our guarantees hold for general Lipschitz set functions that need not be additive, nonnegative, or monotone, and for arbitrary numbers of parts. We obtain these guarantees by connecting equitability with the coloring of Kneser hypergraphs and developing lower bounds on the chromatic numbers of their induced subhypergraphs. Our framework covers several well-studied combinatorial settings and extends to intersections of constraints as well as to simultaneous approximate equitability for multiple set functions. An interesting direction for future work is to understand when such partitions can be found efficiently.

\addcontentsline{toc}{section}{References}
\bibliographystyle{alpha}
\bibliography{references}

\appendix
\section{Large Set Families with Zero Colorability Defect}
\label{appendix:col-def}

This section presents an example of a large set family for which both the colorability defect~\cite{Kriz2000} and the equitable colorability defect \cite{AbyaziSaniAlishahi2018}  are zero. Fix an equi-partition $P_1,\ldots,P_n$ of $E$ and consider the set family \(\mathcal F'=\binom{E}{s} \setminus \bigcup_{i=1}^n\binom{P_i}{s}.\)

Coloring the elements of each part $P_i$ with a distinct color ensures that no set in $\mathcal F'$ is monochromatic. Hence, both the $n$-colorability defect and the equitable $n$-colorability defect of $\mathcal F'$ are zero, and the results in~\cite{Kriz2000,AbyaziSaniAlishahi2018} provide only trivial lower bounds on the chromatic number of $\mathrm{KG}^n(\mathcal F')$. However, we have
\[|\mathcal F'| =\binom{m}{s}-n\binom{m/n}{s} \geq \left(1-\frac{n}{n^s}\right)\binom{m}{s} =\left(1-e^{-(s-1)\log n}\right)\binom{m}{s}. \]

Hence, for $s\geq2$ and $n\geq2$, the family $\mathcal F'$ is large with parameter $\kappa=\frac{s-1}{s}\log n\geq\frac12\log n$. Our result (\Cref{thm:restricted-afl}) therefore gives $\chi(\mathrm{KG}^n(\mathcal F'))=\Omega(t+1)$.
In particular, our chromatic lower bound grows linearly with the deficit $t$, even though both colorability defects are zero.
\end{document}